\documentclass[aps,prx,reprint,superscriptaddress,nofootinbib,floatfix]{revtex4-2}
\usepackage[T1]{fontenc}
\usepackage[utf8]{inputenc}
\usepackage{lmodern}
\usepackage[english]{babel}   

\usepackage{amsmath, amsthm, amssymb, xfrac}
\usepackage{amsfonts}
\usepackage{amsmath}
\usepackage{amssymb}
\usepackage{physics}
\usepackage{comment}
\usepackage{multirow}
\usepackage{makecell}
\usepackage{bm}
\usepackage{graphicx}
\graphicspath{{./}}
\usepackage{placeins}
\usepackage[dvipsnames]{xcolor}   
\usepackage{threeparttable}
\usepackage{float}
\usepackage{marginnote}
\usepackage{xurl}           
\usepackage{hyperref}
\hypersetup{
 bookmarks=true,
 unicode=false,
 pdftoolbar=true,
 pdffitwindow=false,
 pdfstartview={FitH},
 pdfcreator={pdflatex},
 pdfproducer={vim},
 pdfnewwindow=true,
 colorlinks=true,
 linktoc=page,
 linkcolor=blue,
 citecolor=blue,
 filecolor=blue,
 urlcolor=blue
}

\newif\ifshowdiff
\showdifftrue          

\ifshowdiff
\else

\fi

\begin{document}

\title{Advanced microwave control of the V2 center in 4H-SiC: multiphoton ladders, Floquet resonances and dark states}

\author{Adalbert Tibi\'assy}
\affiliation{Department of Physics of Complex Systems, E\"otv\"os Lor\'and University, Egyetem t\'er 1-3, H-1053 Budapest, Hungary}
\affiliation{MTA--ELTE Lend\"{u}let ``Momentum'' NewQubit Research Group, P\'azm\'any P\'eter s\'et\'any 1/A, H-1117 Budapest, Hungary}

\author{Roland Weiszm\"{u}ller}
\affiliation{Department of Physics of Complex Systems, E\"otv\"os Lor\'and University, Egyetem t\'er 1-3, H-1053 Budapest, Hungary}
\affiliation{MTA--ELTE Lend\"{u}let ``Momentum'' NewQubit Research Group, P\'azm\'any P\'eter s\'et\'any 1/A, H-1117 Budapest, Hungary}

\author{L\'{a}szl\'{o} Oroszl\'{a}ny}
\affiliation{Department of Physics of Complex Systems, E\"otv\"os Lor\'and University, Egyetem t\'er 1-3, H-1053 Budapest, Hungary}

\author{Viktor Iv\'{a}dy}
\email{ivady.viktor@ttk.elte.hu}
\affiliation{Department of Physics of Complex Systems, E\"otv\"os Lor\'and University, Egyetem t\'er 1-3, H-1053 Budapest, Hungary}
\affiliation{MTA--ELTE Lend\"{u}let ``Momentum'' NewQubit Research Group, P\'azm\'any P\'eter s\'et\'any 1/A, H-1117 Budapest, Hungary}

\date{\today}

\begin{abstract}

Silicon vacancies in silicon carbide is among the most promising platforms for quantum computing and quantum sensing in solids. Owing to their quartet spin, small zero-field splitting, nonlinear Zeeman interaction, and the abundance of nearby nuclear spins, these defects can exhibit highly complex dynamics. In this work, we systematically investigate the properties of microwave-driven V2 centers in low magnetic field regimes, focusing on non-conventional driving pathways. By developing predictive numerical simulations beyond the rotating-wave approximation, we identify all single-quantum transitions driven by the linear Zeeman term and the double-quantum transitions opened by the nonlinear Zeeman terms. At high microwave powers, we uncover multi-photon driving mechanisms, zero-photon Floquet resonances at the ground-state level anticrossings, and coherent population trapping when multiple transitions are simultaneously addressed. We further extend our analysis to few-nuclear spin configurations, which add an additional layer of complexity to the system. Our findings provide a foundation for exploiting silicon vacancies in nuclear spin-based and entanglement-enhanced sensing at low magnetic fields, as well as in emerging quantum  computing schemes.

\end{abstract}

\maketitle

\section{Introduction}

Optically addressable point defects in wide-band-gap semiconductors have become one of the leading hardware platforms for quantum sensing, quantum communication and quantum information processing~\cite{Awschalom2018, doherty_nitrogen-vacancy_2013, schirhagl_nitrogen-vacancy_2014, atature_material_2018}. Among the available host materials, silicon carbide is particularly relevant. It combines defect physics comparable to that of the NV center diamond~\cite{doherty_nitrogen-vacancy_2013} with a mature, wafer-scale and CMOS-compatible fabrication technology~\cite{Castelletto2020, Wellmann2018, Kimoto2016}. Colour centers in 4H-SiC can be integrated into nanophotonic cavities, waveguides and electrically driven diodes without losing their spin-optical coherence~\cite{babin_fabrication_2022, lukin_4h-silicon-carbide--insulator_2020, nagasawa_prominent_2021, Powell2022}, and narrow optical linewidth~\cite{nagy_narrow_2021}, which is a prerequisite for photon-mediated entanglement between remote nodes.

The negatively charged silicon vacancy $\mathrm{V}_\mathrm{Si}^-$ is one of the most thoroughly characterised of these centers~\cite{sorman_silicon_2000, mizuochi_continuous-wave_2002, janzen_silicon_2009}. In 4H-SiC it occupies the two inequivalent lattice sites, giving rise to the V1 (hexagonal, $h$) and V2 (quasi-cubic, $k$) centers~\cite{viktor_V1V2_id}. Both have an $S = 3/2$ ground state whose $C_{3v}$-symmetric quartet is split by a small axial zero-field splitting (ZFS), $2D \approx 70$~MHz for V2, and both can be initialised and read out optically at room temperature~\cite{widmann_coherent_2015, nagy_high-fidelity_2019}. Millisecond coherence times in natural-abundance material~\cite{simin_locking_2017, yang_electron_2014}, near-Fourier-limited optical lines~\cite{nagy_high-fidelity_2019, udvarhelyi_spectrally_2019} and recently established spin-selective decay rates~\cite{liu_silicon_2024, park_mechanism_2024} make the V2 center an appealing building block of a spin-photon interface. In parallel, the surrounding $^{29}$Si and $^{13}$C nuclear spins have been developed into long-lived quantum memories with single-shot readout~\cite{hesselmeier_high-fidelity_2024, lai_single-shot_2024} and into scalable multi-qubit registers~\cite{parthasarathy_scalable_2023, Son2019_ligand, kuna_localization_2025}.

What distinguishes the silicon vacancy from the more widely studied $S = 1$ systems is its half-integer high-spin character and small zero-field splitting value,  which makes its control different. A quartet ground state supports not only the conventional $\Delta m_\mathrm{S} = \pm 1$ magnetic-dipole transitions but also higher-rank spin operators~\cite{ivady_first_2018}. In particular, the cubic terms of the Zeeman interaction, parametrised by $g_{3\parallel}$ and $g_{3\perp}$\cite{simin_all-optical_2016}, couple states by  $\Delta m_\mathrm{S} > \pm 1$\cite{tarasenko_spin_2018, simin_all-optical_2016}. Such terms, cubic in the spin operators and linear in the magnetic field, are allowed by the trigonal $C_{3v}$ symmetry of the defect only for $S \geq 3/2$ and their magnitude is set by the spin-orbit coupling, which admixes excited orbital states into the spin quartet. Multi-photon, multi-quantum transitions have been observed experimentally in optically detected magnetic resonance (ODMR) of silicon vacancies in 6H-SiC~\cite{singh_multi-photon_2022}. The cubic Zeeman terms were introduced to explain the otherwise forbidden $\Delta m_\mathrm{S} = \pm 2$ transitions and the ground-state level anticrossing (GSLAC) that enable all-optical, microwave-free dc magnetometry with silicon-vacancy ensembles~\cite{simin_all-optical_2016}, while magnetometry and thermometry based on microwave-driven ODMR have also been demonstrated~\cite{kraus_magnetic_2014, tahara_quantum_2025}. In the all-optical experiments the photoluminescence changes at the level anticrossing fields without any radio-frequency drive~\cite{simin_all-optical_2016, anisimov_optical_2016}.An excited-state level anticrossing has likewise been used for all-optical thermometry~\cite{anisimov_optical_2016}. 

Because the ZFS is small, the whole quartet spans only a few hundred megahertz and the GSLACs occur at fields of a few tens of Gauss. A single microwave source can therefore address every transition of the manifold, and the spin can be tuned through both crossings with a small permanent magnet. This flexibility comes at a cost that the existing literature has largely left unexplored. Three assumptions that are safe for a well-isolated two-level qubit all fail here. First, when the Rabi frequency becomes comparable to the transition frequencies themselves, the counter-rotating terms of a linearly polarised drive can no longer be discarded, and multi-photon pathways, Bloch-Siegert shifts and drive-induced level hybridisation appear. The natural language for this regime is Floquet theory~\cite{eckardt_high-frequency_2015, bukov_universal_2015}, which has become a standard tool for strongly driven superconducting and spin qubits~\cite{shevchenko_landau-zener-stuckelberg_2010, silveri_quantum_2017, oliver_mach-zehnder_2005}, but which, to our knowledge, has not yet been used to classify the driven low-field response of the quartet spin of the silicon vacancy. Second, several transitions of the quartet can be simultaneously near-resonant with the same drive, so that the response is governed by three-level rather than two-level physics, with dark states and coherent population trapping as generic consequences. Third, at the GSLACs the electron-spin gaps vanish and even weak hyperfine couplings dominate the eigenstate composition, so the electron and the nuclear degrees of freedom cannot be treated separately~\cite{ivady_theoretical_2015, Son2019_ligand, bulancea-lindvall_isotope-purification-induced_2023}.

Here we address these three points together and use them to extend the control toolbox of the V2 center. We perform exact, beyond-rotating-wave-approximation time evolution of the driven spin Hamiltonian, including the ZFS, the linear and cubic Zeeman terms, the nuclear Zeeman terms and \textit{ab initio} hyperfine tensors, and map the time-averaged spin response over the full plane of static magnetic field and drive frequency. We first identify every single- and double-quantum transition permitted by the linear and non-linear drive and show how the cubic static term renormalises the $m_\mathrm{S} = \pm 3/2$ $g$ factor. Raising the drive amplitude, we resolve two- and three-photon replicas of all of these lines and show that their relative intensities follow from angular-momentum selection rules alone. We then turn to the two frequency-independent features, $M_1$ and $M_2$, that appear at the GSLAC fields, and identify them as zero-photon Floquet resonances: the two crossing levels are hybridised at second order in the drive amplitude through a virtual absorption-emission pair, so the position of the resonance is fixed by the static degeneracy and is essentially independent of the drive frequency. Next we show that at the crossings of driven transition lines three levels are addressed at once, forming ladder, $\Lambda$ or V configurations. Where the initial state overlaps with the dark state, coherent population trapping suppresses the expected transfer, while where it does not, the crossing shows an Autler-Townes splitting. Finally we add one, two and three $^{29}$Si nuclear spins and show how each GSLAC fragments into a set of sub-anticrossings whose visibility is dictated by which components of the hyperfine tensor can mix the crossing states. Detailed derivations of the effective $g$ factor, the line shape of the time averaged response, the Floquet analysis of the $M$ features, the $\Lambda$ and V scheme analysis, the hyperfine coupling strengths of $^{29}$Si and $^{13}$C, the hyperfine mixing at the sub-anticrossings and the case of a $^{13}$C nuclear spin are given in the Supplementary Material.

\section{Results}

The system under investigation is the V2 center in 4H-SiC, an $S = 3/2$ defect whose spin dynamics is described by using a Hamiltonian that includes the zero-field splitting, the linear and non-linear Zeeman interactions, and, when nuclear spins are included, the nuclear Zeeman and the hyperfine coupling to the surrounding $^{29}$Si nuclei. The full Hamiltonian of the system reads as
\begin{equation}
\begin{split}
H_{\mathrm{full}} = {}& H_{\mathrm{ZFS}} + H_{\mathrm{Zee;lin}}^{\mathrm{e^-}}(t) + H_{\mathrm{Zee;non-lin}}^{\mathrm{e^-}}(t) \\
& + \sum_{i=1}^{N} \left[ H_{\mathrm{Zee;\mathrm{nuc}}}^{(i)}(t) + H_{\mathrm{hyp}}^{(i)} \right],
\end{split}
\label{eq:full_hamiltonian}
\end{equation}
where $H_{\mathrm{ZFS}}$ denotes the zero-field splitting arising from the high-spin ground state of the defect, $H_{\mathrm{Zee;lin}}^{\mathrm{e^-}}(t)$ and $H_{\mathrm{Zee;non-lin}}^{\mathrm{e^-}}(t)$ describe the linear and non-linear components of the electron Zeeman interaction, respectively, $H_{\mathrm{Zee;\mathrm{nuc}}}^{(i)}(t)$ is the Zeeman interaction of the $i$-th nuclear spin, and $H_{\mathrm{hyp}}^{(i)}$ is the hyperfine coupling between the electron spin and the $i$-th nuclear spin. The explicit form of each term is given in Methods. We first analyze the system in the absence of nuclear spins, before extending the model to include one or more $^{29}$Si nuclei. We begin with an analysis of the resulting energy spectrum and the transitions that emerge under coherent drive. We then examine the ground-state level crossings and the anticrossings that arise once the hyperfine interaction is included, and conclude with simulations of multi-spin systems, in which the electron spin of the defect is coupled to several nuclear spins simultaneously.

\begin{figure*}[t]
    \centering
    \includegraphics[width=\textwidth]{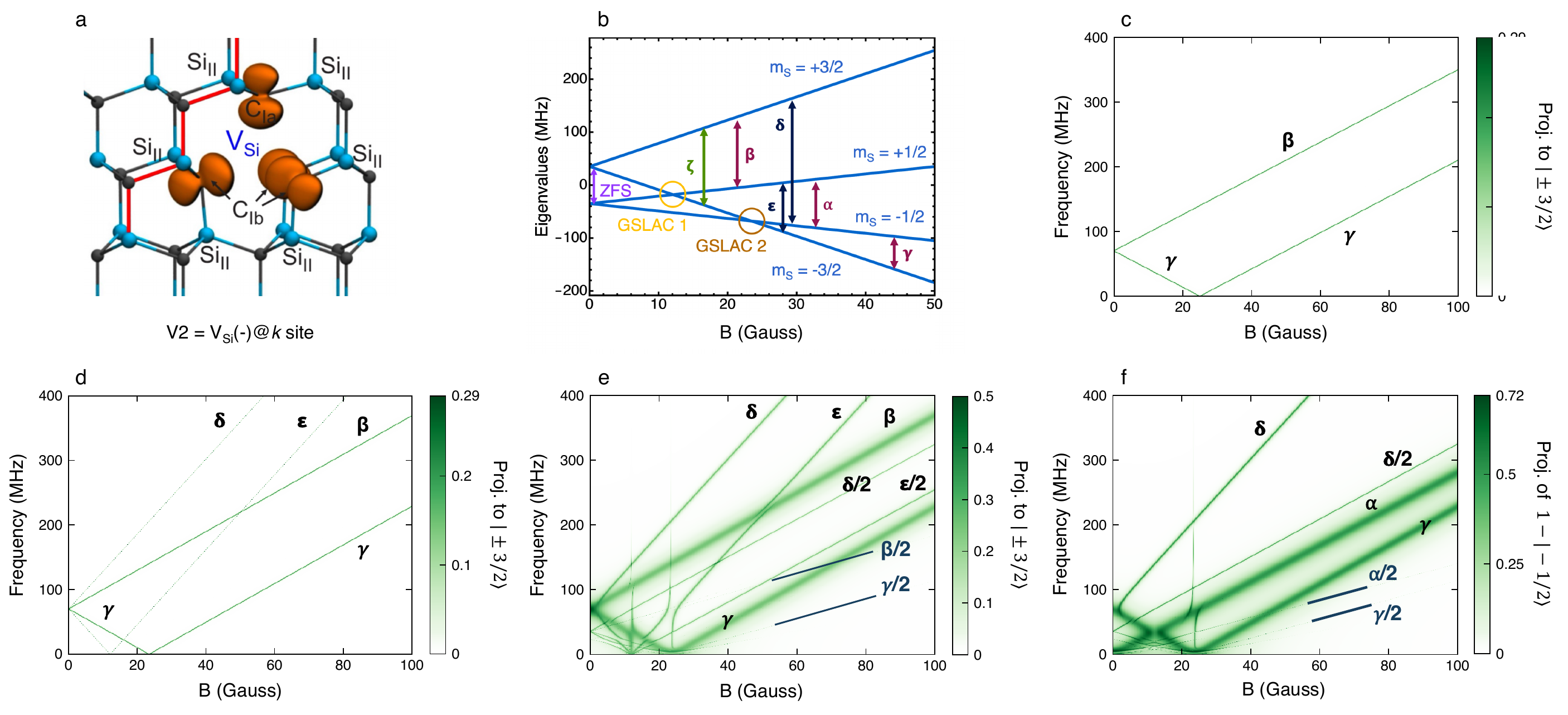}
    \caption{\small\textbf{Spectrum and driven transitions of the V2 center.}
    \textbf{a} The V2 center, a negatively charged silicon vacancy at the quasi-cubic $k$ site of 4H-SiC. Orange lobes are an isosurface of the , and $\mathrm{C_I}$ and $\mathrm{Si_{II}}$ label the first-neighbour carbon and second-neighbour silicon atoms.
    \textbf{b} Eigenvalues of the static Hamiltonian versus field along the $c$ axis. The ZFS $2D = 70$~MHz separates the $m_\mathrm{S} = \pm 1/2$ and $\pm 3/2$ subspaces. Arrows mark the transitions $\alpha$, $\beta$, $\gamma$ ($\Delta m_\mathrm{S} = \pm 1$), $\delta$, $\varepsilon$ ($\pm 2$) and $\zeta$ ($\pm 3$, not driven). Grey dashed lines are the $\lvert\pm 3/2\rangle$ levels for the linear Zeeman term alone.  Circles mark GSLAC-1 ($12.09$~G) and GSLAC-2 ($23.43$~G).
    \textbf{c} Time-averaged projection onto $m_\mathrm{S} = \pm 3/2$ versus magnetic field and drive frequency, when the cubic Zeeman terms are switched off (static and drive), $B_x = 0.2$~G, $\rho_0 = \rho_{\pm 1/2}$.  
    \textbf{d} The same \textbf{c} but with cubic terms included ($g_{3\parallel} = 0.6$, $g_{3\perp} = 0.2$), where two new transitions $\delta$ and $\varepsilon$ appear.
    \textbf{e} The same as \textbf{d} with $B_x = 4$~G. All lines broaden and the two-photon replicas appear at half the zero-field frequency and slope of their parents. 
    \textbf{f} $\rho_0 = \rho_{-1/2}$, plotting $1 - \langle -1/2\rvert\rho\lvert -1/2\rangle$, which makes $\alpha$ and $\alpha/2$ observable. Colour scales in \textbf{c}--\textbf{f} are linear and saturated so that weak lines stay visible. 
    }
    \label{fig:fig_1}
\end{figure*}

\subsection{Spectrum and driven transitions}
Considering the time-independent part of the electron spin Hamiltonian, one can calculate the fine structure of the V2 center. The time-independent contributions consist of the zero-field splitting together with the time-independent linear and non-linear  electron Zeeman terms. These terms, introduced in Eq.~\ref{eq:full_hamiltonian}, can be expressed as
\begin{equation}
\begin{split}
\hat{H}_\text{static} = {}& D \left( S_z^2 - \dfrac{S(S+1)}{3} \hat{1} \right) + g_\parallel \mu_B B_z S_z \\
& + g_{3\parallel} \mu_B B_z \dfrac{S_+^3 - S_-^3}{4i}.
\end{split}
\label{eq:H_static}
\end{equation}
For further detail on this Hamiltonian, we refer to Ref.~\cite{simin_all-optical_2016} and Methods section.
As shown in Fig.~\ref{fig:fig_1}b, the Zeeman interaction lifts the degeneracy of the spin states  and gives rise to the quartet structure. The splitting between the $m_\mathrm{S} = \pm 1/2$ and $m_\mathrm{S} = \pm 3/2$ states at $B = 0$ is caused by the zero-field splitting, $\hat{H}_\text{ZFS}$, originating from the high spin of the V2 center.

Figure~\ref{fig:fig_1}c shows the transitions induced by the linear component of the drive Hamiltonian, obtained by restricting Eq.~\ref{eq:full_hamiltonian} to the perpendicular linear Zeeman term,
\begin{equation}
\hat{H}_{\mathrm{drive}} = g_{\perp} \mu_B B_x(t) \, \frac{S_+ + S_-}{2},
\label{eq:drive_linear}
\end{equation}
where $B_x(t)$ denotes the time-dependent driving field applied perpendicular to the quantization axis, and $g_{\perp}$ is the corresponding transverse gyromagnetic factor. Since $\hat{H}_{\mathrm{drive}}$ contains only the ladder operators $S_+$ and $S_-$ in linear order, it permits exclusively $\Delta m_\mathrm{S} = \pm 1$ transitions. The system was initialized in the mixed density operator $\rho_0 = \rho_{\pm 1/2} = \tfrac{1}{2}\left(\lvert -1/2\rangle\langle -1/2\rvert + \lvert 1/2\rangle\langle 1/2\rvert\right)$, and the resulting heatmap displays the time-averaged projection onto the $m_\mathrm{S} = \pm 3/2$ subspace as a function of the external magnetic field and drive frequency. Under these conditions, the $\Delta m_\mathrm{S} = \pm 1$ selection rule imposed by the linear drive term allows the $\alpha$, $\beta$, and $\gamma$ transitions in principle. However, since the heatmap only resolves the population transferred into the $m_\mathrm{S} = \pm 3/2$ manifold, the $\alpha$ transition remains invisible, as it does not change the population of that manifold. The $\beta$ and $\gamma$ transitions, corresponding to $+1/2 \leftrightarrow +3/2$ and $-1/2 \leftrightarrow -3/2$, respectively, appear instead as lines of opposite slope. At $B = 24.98$~G the frequency of the $\gamma$ transition approaches zero, signaling the vanishing of the energy gap between the $m_\mathrm{S} = -1/2$ and $m_\mathrm{S} = -3/2$ states. This is GSLAC-2 of the linear model. With the static cubic term included it moves to $23.43$~G, the value marked in Fig.~\ref{fig:fig_1}b (see below). The slope of the $\gamma$ transition is therefore negative below GSLAC-2 and becomes positive above it, and its magnitude matches that of the $\beta$ transition, a consequence of the identical gyromagnetic factors of the two $m_\mathrm{S} = \pm 3/2$ states.

Including the non-linear component of the Zeeman interaction in the drive Hamiltonian,
\begin{gather}
\begin{split}
\hat{H}_{\mathrm{drive}} = {}& g_{\perp} \mu_B B_x(t) \, \frac{S_+ + S_-}{2} \\
& + g_{3\perp} \mu_B B_x(t) \, \frac{\{S_+^2, S_z\} - \{S_-^2, S_z\}}{2i},
\end{split}
\label{eq:drive_nonlinear}\\
\{\hat A, \hat B\} \equiv \tfrac{1}{2}\left(\hat A \hat B + \hat B \hat A\right),
\nonumber
\end{gather}
where the curly brackets denote half of the anticommunicator. We use this definition because it is the one of Simin \textit{et al.}~\cite{simin_all-optical_2016}, from which the  experimental values of $g_{3\parallel}$ and $g_{3\perp}$ are taken. The time dependent field is $B_x(t) = 
B_x \cos(2\pi\nu t)$ with amplitude $B_x $ and frequency $\nu$. The non-linear drive term introduces the ladder operators $S_{\pm}^2$, which allow $\Delta m_\mathrm{S} = \pm 2$ transitions in addition to the $\Delta m_\mathrm{S} = \pm 1$ transitions already permitted by the linear term. The system was again initialized in $\rho_0 = \rho_{\pm 1/2}$, and Fig.~\ref{fig:fig_1}d shows the resulting time-averaged projection onto the $m_\mathrm{S} = \pm 3/2$ subspace as a function of external magnetic field and drive frequency. Alongside the $\beta$ and $\gamma$ transitions, the $\delta$ and $\varepsilon$ transitions, corresponding to the $\Delta m_\mathrm{S} = \pm 2$ processes, become visible as a direct consequence of the $S_{\pm}^2$ terms in the drive Hamiltonian, together with the static cubic term, which admixes $\lvert \mp 3/2\rangle$ into the $\lvert \pm 3/2\rangle$ eigenstates so that the linear drive also acquires a $\Delta m_\mathrm{S} = \pm 2$ matrix element. For $g_{3\perp} = 0.2$ and $g_{3\parallel} = 0.6$ the two contributions are of similar size and add constructively. At $B_x  = 4$~G, they give Rabi frequencies of about $1.0$ and $1.4$~MHz, respectively, and $2.4$~MHz together, against $9.5$~MHz for $\beta$ (Supplementary Material Note~S2). Notably, the $\delta$ and $\varepsilon$ lines exhibit a steeper slope than the $\Delta m_\mathrm{S} = \pm 1$ transitions, because the $\Delta m_\mathrm{S} = \pm 2$ jumps result in a doubled effective gyromagnetic factor for those transitions. As seen in Fig.~\ref{fig:fig_1}c, we can identify GSLAC-1 at $B = 12.09$~G ($1.209$~mT), which refers to the avoided crossing of the $m_\mathrm{S} = +1/2$ and $m_\mathrm{S} = -3/2$ states.

Due to the static non-linear Zeeman term, the slopes of the $\beta$ and $\gamma$ transitions increase relative to the linear-only case. The static $S_{\pm}^3$ term mixes the two $m_\mathrm{S} = \pm 3/2$ states, so that the eigenstates of the $\lvert\pm 3/2\rangle$ subspace acquire an effective gyromagnetic factor
\begin{equation}
g_{\mathrm{eff}} = \sqrt{g_{\parallel}^2 + g_{3\parallel}^2} > g_{\parallel}.
\label{eq:geff}
\end{equation}
With $g_{\parallel} = 2.0023$ and $g_{3\parallel} = 0.6$\cite{simin_all-optical_2016} this gives $g_{\mathrm{eff}} = 2.090$, and the two eigenstates are superpositions of $\lvert +3/2\rangle$ and $\lvert -3/2\rangle$ with the field independent mixing angle $\theta$, $\tan 2\theta = g_{3\parallel}/g_\parallel$, which gives $\theta = 8.34^\circ$ and $\sin\theta \approx 0.145$. The cubic term thus causes a $4.4\%$ increase in slope that is directly visible in the maps and that also shifts both GSLAC fields to lower values, by $0.40$~G at GSLAC-1 and $1.54$~G at GSLAC-2, see more in Supplementary Material Note~S1.

To investigate the effect of increased driving power, the drive amplitude was raised to 4~G while keeping the system initialized in $\rho_0 = \rho_{\pm 1/2}$ and retaining both the linear and non-linear Zeeman terms in the drive Hamiltonian. Since no additional ladder operators are introduced by increasing the amplitude, the set of allowed single-photon transitions remains unchanged, however, multiphoton processes become significantly more prominent at this higher driving strength. As shown in Fig.~\ref{fig:fig_1}e, the $\beta$, $\gamma$, $\delta$, and $\varepsilon$ lines, already visible at low amplitude, become noticeably brighter and broader. This power broadening follows from the amplitude dependence of the Rabi frequency $\Omega_{ij} = \hbar^{-1}\langle i \rvert \hat V \lvert j \rangle$, where $\hat V = g_\perp \mu_B B_x \, S_x + g_{3\perp}\mu_B B_x \, \hat T$ is the drive operator of Eq.~\ref{eq:drive_nonlinear} at amplitude $B_x $ and $\hat T$ its cubic part. 
Because the simulated system is closed, the time averaged population of the upper level of a driven pair of states $i$ and $j$ is $\tfrac{1}{2}\Omega_{ij}^2/(\Omega_{ij}^2 + \Delta^2)$ with detuning $\Delta$. The line therefore has a full width at half maximum of $2\Omega_{ij}$ and grows linearly with $B_x$, as derived in Supplementary Material Note~S2. 

In addition to this broadening, four new lines emerge, labeled $\beta/2$, $\gamma/2$, $\delta/2$, and $\varepsilon/2$, corresponding to two-photon absorption processes associated with the original $\beta$, $\gamma$, $\delta$, and $\varepsilon$ transitions, respectively. Each of these lines originates at half the zero-field frequency of its single-photon counterpart and exhibits half the slope, confirming their two-photon character. Notably, the $\beta/2$ and $\gamma/2$ lines display substantially lower intensity than $\delta/2$ and $\varepsilon/2$, despite all four arising from two-photon absorption. This asymmetry reflects the underlying selection rules. In time-dependent perturbation theory the amplitude of an $n$-photon process is a product of $n$ matrix elements of the drive operator $\hat V$, and we call each such factor a vertex. A vertex of the linear term $S_x$ changes $m_\mathrm{S}$ by $\pm 1$, whereas a vertex of the cubic drive term $\hat T$, which contains $S_\pm^2$, changes it by $\pm 2$. A product of two linear vertices therefore connects states with $\Delta m_\mathrm{S} = 0$ or $\pm 2$, so the two-photon $\delta/2$ and $\varepsilon/2$ lines are reached through the strong linear term alone. A two-photon $\Delta m_\mathrm{S} = \pm 1$ process cannot be built from two linear vertices. It requires either one vertex of the weak $g_{3\perp}$ drive term, or the static $g_{3\parallel}$ admixture of $\lvert \mp 3/2\rangle$ into the $\lvert \pm 3/2\rangle$ eigenstates, which allows two linear vertices to reach the admixed component. The $\beta/2$ and $\gamma/2$ lines are therefore allowed but weaker. This counting relies on the change of $m_\mathrm{S}$ produced by each spin operator, not on the angular momentum carried by a photon, since the drive is linearly polarised. Multi-photon, multi-quantum lines have also been reported in ODMR measurements on silicon-vacancy ensembles in 6H-SiC~\cite{singh_multi-photon_2022}, which supports the validity of our beyond-rotating-wave treatment.

By changing both the initialization method and the states projected onto the heatmap, the $\alpha$ transition, occurring between $m_\mathrm{S} = -1/2 \leftrightarrow +1/2$, also becomes observable in the simulations. Specifically, if the system is initialized in the density operator $\rho_0 = \rho_{-1/2}$ and the heatmap instead shows the population deviation from this initial state, the $\alpha$ transition becomes visible, as shown in Fig.~\ref{fig:fig_1}f. Only transitions that originate from or terminate in $\lvert -1/2 \rangle$ contribute, so the map is dominated by $\alpha$, $\gamma$ and $\delta$ together with their two-photon replicas at half the slope. The $\alpha$ line is of particular practical interest for control, as it connects the two states that optical pumping cannot distinguish~\cite{park_mechanism_2024, tahara_quantum_2025}.

\begin{figure*}[t]
    \centering
    \includegraphics[width=\textwidth]{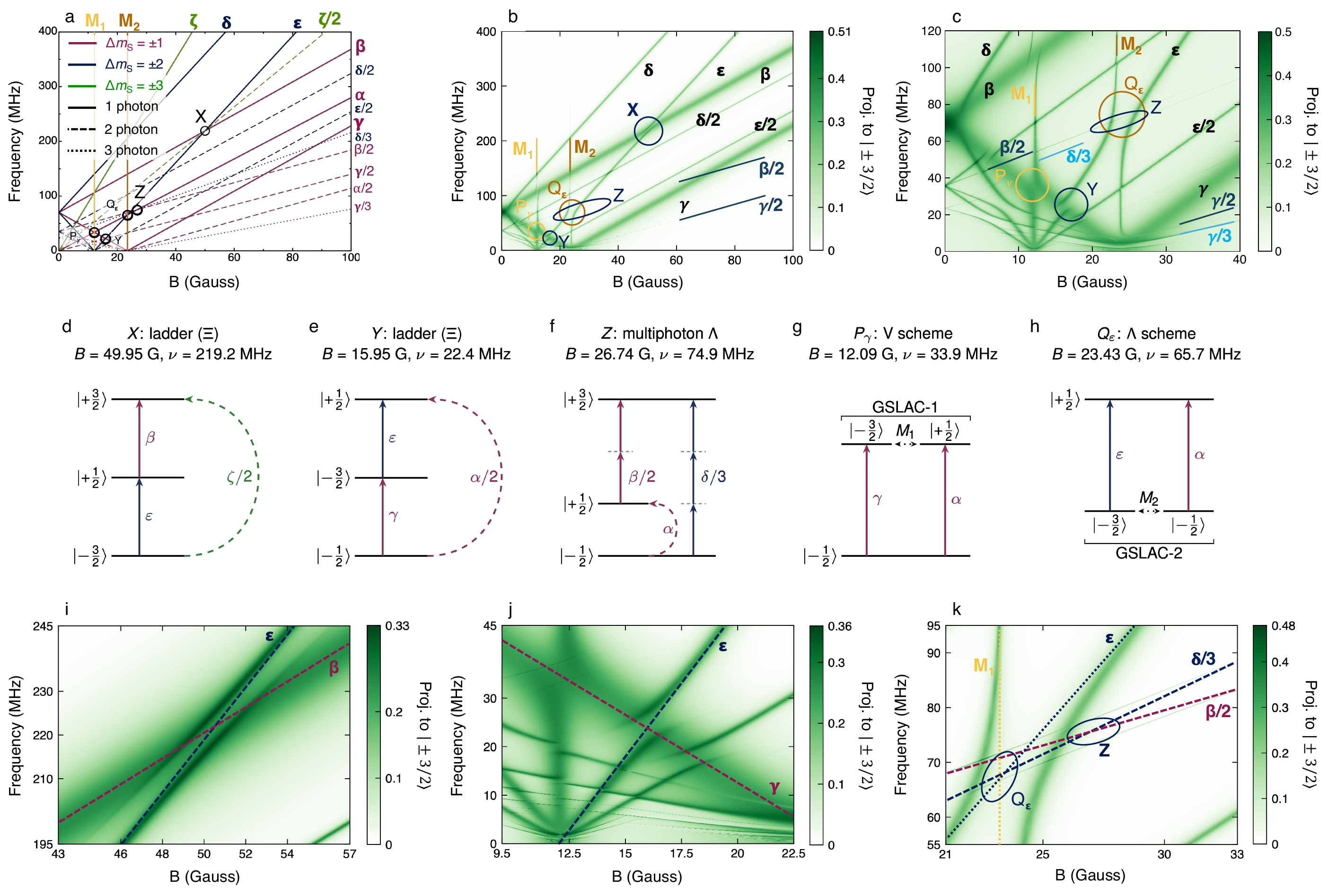}
   \caption{\small\textbf{Multiphoton ladder, Floquet resonances and coherent population trapping.}
    \textbf{a} Projection onto $m_\mathrm{S} = \pm 3/2$ at $B_x = 4$~G (data of Fig.~\ref{fig:fig_1}e). $M_1$, $M_2$ mark the GSLAC fields, and the circle marks $X$.
    \textbf{b} Low-field region of the same map: three-photon lines $\gamma/3$, $\delta/3$ at one third of the parent frequency and slope. Circles mark $Y$, $Z$, $P_\gamma$, $Q_\varepsilon$.
    \textbf{c} Calculated positions of all transitions and their $n$-photon replicas, $\nu_n = \nu_1/n$ (colour: $\Delta m_\mathrm{S}$, style: photon number). Orange lines mark the GSLAC fields. It reproduces all features of \textbf{a},\textbf{b}. The $\zeta$ line is shown for reference only and is not driven. The lines $\zeta/2$, $\alpha/2$ and $\alpha$ are the third sides of the triangles at $X$, $Y$ and $Z$.
    \textbf{d}--\textbf{h} Level schemes of the five crossings, drawn in true energy order. At each crossing two driven transitions share one level, and the dashed curved arrow is the replica of the third side of the triangle, which becomes resonant at the same point. $X$ (ladder, $\Xi$): $\varepsilon$ and $\beta$ in sequence, $-3/2 < +1/2 < +3/2$, at $49.96$~G, $219.2$~MHz, with third side $\zeta/2$. $Y$ (ladder, $\Xi$): $\gamma$ and $\varepsilon$ in sequence, $-1/2 < -3/2 < +1/2$, at $15.95$~G, $22.4$~MHz, with third side $\alpha/2$. $Z$ (multiphoton $\Lambda$): $\beta/2$ and $\delta/3$ end in $\lvert +3/2\rangle$, at $26.74$~G, $74.9$~MHz (dashed: virtual levels), with third side $\alpha$. $P_\gamma$ (V): $\gamma$ and $\alpha$ start from $\lvert -1/2\rangle$ and end in the degenerate pair $\lvert +1/2\rangle$, $\lvert -3/2\rangle$ of GSLAC-1, at $12.09$~G, $33.9$~MHz. $Q_\varepsilon$ ($\Lambda$): $\varepsilon$ and $\alpha$ end in $\lvert +1/2\rangle$ and start from the degenerate pair $\lvert -3/2\rangle$, $\lvert -1/2\rangle$ of GSLAC-2, at $23.43$~G, $65.7$~MHz. In $P_\gamma$ and $Q_\varepsilon$ the degenerate pair is coupled by $M_1$ and $M_2$ (dotted).
    \textbf{i}--\textbf{k} Dedicated fine grid simulations of the $X$, $Y$ and $Z$ regions (not crops of \textbf{a}), with the calculated positions overlaid.}
    \label{fig:fig_2}
\end{figure*}

\subsection{The multiphoton ladder}
Figures~\ref{fig:fig_1}e and f show that the strongly driven system develops a set of features that cannot be described as a simple superposition of independent resonances. We analyse them in Fig.~\ref{fig:fig_2}, and it is convenient to start from the road map of Fig.~\ref{fig:fig_2}a, which collects the calculated position of every transition and of every $n$-photon replica in the same plane. An $n$-photon process satisfies $h\nu_n(B) = \Delta E(B)/n$, so it appears at $\nu_1(B)/n$ with a slope reduced by the same factor, and its visibility is governed by the number of cubic vertices that the $n$-photon process needs, by the vertex counting argument given above. All features observed on Figs.~\ref{fig:fig_2}b and c are accounted for by these lines.

The enlarged low-field region of Fig.~\ref{fig:fig_2}c reveals the third rung of this ladder. Two weak lines start at approximately one third of the zero-field frequency of the $\delta$ and $\gamma$ transitions and rise with one third of their slope. We identify them as the three-photon processes $\delta/3$ and $\gamma/3$. Consistently with the rank argument, $\gamma/3$ ($\Delta m_\mathrm{S} = \pm 1$, reachable with three linear vertices) is comparatively bright, whereas $\delta/3$ ($\Delta m_\mathrm{S} = \pm 2$, which three linear vertices cannot give, so one cubic vertex is needed) is weak and only becomes resolvable at the highest amplitudes considered. The practical relevance of the $n$ photon transitions is that it multiplies the number of frequencies at which a given pair of levels can be addressed. For instance, at $B = 40$~G, the $\delta$ transition can be driven at $301.6$, $150.8$ or $100.5$~MHz, which allows the same population transfer to be performed in a frequency band chosen for convenience, for example to avoid spectral crowding from neighbouring lines or to keep the drive below the cut-off of a resonator.

\subsection{Frequency-independent Floquet resonances at the level anticrossings}
Two features of Fig.~\ref{fig:fig_2}b and c do not fit into the multiphoton ladder at all. Labelled $M_1$ and $M_2$, they are nearly vertical in the $(B,\nu)$ plane, they sit at $B = 12.09$~G and $B = 23.43$~G, that is exactly at GSLAC-1 and GSLAC-2, they are absent at $B_x = 0.2$~G and strong at $B_x = 4$~G, and their intensity decays gradually towards high frequency. These resonances be understood in the Floquet picture, and we summarise the argument here, while the full derivation is given in Supplementary Material Note~S3.

Writing the Hamiltonian as $\hat H(t) = \hat H_0 + \hat V \cos(\omega t)$ with $\hat V$ the drive operator of Eq.~\ref{eq:drive_nonlinear}, the quasi-energy spectrum is obtained by diagonalising the Floquet Hamiltonian in the extended space spanned by $\lvert a, n\rangle = \lvert a \rangle e^{in\omega t}$, where $\lvert a \rangle$ are eigenstates of $\hat H_0$ with energies $E_a$ and $n$ counts the photons~\cite{shirley_solution_1965, sambe_steady_1973, grifoni_driven_1998}. The diagonal elements are $E_a + n\hbar\omega$ and the drive connects sectors differing by one photon, $\langle a, n\pm 1 \rvert \hat H_\mathrm{F} \lvert b, n \rangle = V_{ab}/2$. In this extended space the states $\lvert a, m\rangle$ and $\lvert b, m+n\rangle$ become degenerate whenever
\begin{equation}
E_a - E_b = n \hbar \omega ,
\label{eq:floquet_resonance}
\end{equation}
which is the usual $n$-photon resonance condition between the eigenstates $\lvert a\rangle$ and $\lvert b\rangle$ of $\hat H_0$. The drive couples the two states, directly for $n = 1$ and through intermediate states for $n > 1$, and turns their crossing into an avoided crossing of the quasi-energies, whose gap sets the Rabi frequency of the transition. For $n \geq 1$ this reproduces the whole multiphoton ladder of Fig.~\ref{fig:fig_2}a. The case $n = 0$ is qualitatively different. It is satisfied at the static degeneracy $E_a = E_b$ for \emph{any} drive frequency, and it therefore produces a vertical line in the $(B,\nu)$ plane. This is precisely the condition met at the two GSLACs, where $\varepsilon \to 0$ and $\gamma \to 0$, respectively.

A degenerate pair in the same photon sector is not coupled directly by $\hat V$, since the drive changes $n$ by one. The leading coupling is of second order and proceeds through a virtual absorption followed by a virtual emission, or the reverse, via the intermediate states $\lvert c, n\pm 1\rangle$. Degenerate second-order perturbation theory in the extended space gives the effective matrix element
\begin{equation}
W_{ab} = \frac{1}{2}\sum_{c \neq a,b} V_{ac} V_{cb} \, \frac{\bar E - E_c}{(\bar E - E_c)^2 - (\hbar\omega)^2},
\label{eq:Weff}
\end{equation}
where $\bar E = (E_a + E_b)/2$, together with the corresponding Bloch-Siegert shifts of the individual levels~\cite{bloch_magnetic_1940, shevchenko_landau-zener-stuckelberg_2010}. Equation~\ref{eq:Weff} explains every observed property of the $M$ features. It is quadratic in $\hat V$ and hence in the drive amplitude, $W_{ab} \propto B_x^2$, which accounts for the threshold behaviour: at $0.2$~G the induced gap is far below the residual splitting and the linewidth, at $4$~G it is not. It is essentially frequency independent as long as $\hbar\omega$ is small compared with the level spacings that enter the denominators, and it falls off as $1/\omega^{2}$ once $\hbar\omega$ exceeds them, which is the observed fading towards the top of the maps. The same denominators make the Bloch-Siegert shifts of $E_a$ and $E_b$ unequal and weakly frequency dependent, so the degeneracy field acquires a small drift with $\omega$: this is the slight tilt of the $M$ lines, which is largest at low frequency and vanishes asymptotically at high frequency.

The selection rules that follow from the product $V_{ac}V_{cb}$ in Eq.~\ref{eq:Weff} distinguish the two features. Since $M_1$ and $M_2$ are zero-photon ($n = 0$) processes, the leading coupling contains an even number of drive vertices. With the linear drive alone, whose vertices change $m_\mathrm{S}$ by $\pm 1$, two vertices give only $\Delta m_\mathrm{S} = 0$ or $\pm 2$. At GSLAC-1 the crossing pair $\lvert +1/2\rangle$, $\lvert -3/2\rangle$ differs by $\Delta m_\mathrm{S} = 2$, which is reached by two linear vertices through the intermediate state $\lvert -1/2 \rangle$, so that $W \propto g_\perp^2$ and $M_1$ is present even without any cubic term. At GSLAC-2 the pair $\lvert -1/2\rangle$, $\lvert -3/2\rangle$ differs by $\Delta m_\mathrm{S} = 1$, which the linear drive alone can never provide. Each of the two cubic terms opens this channel. The drive term $g_{3\perp}$ supplies a $\Delta m_\mathrm{S} = \pm 2$ vertex, so that the pathway $\lvert -1/2\rangle \to \lvert +1/2\rangle \to \lvert -3/2\rangle$ gives $W \propto g_\perp g_{3\perp}$. The static term $g_{3\parallel}$ admixes $\lvert +3/2\rangle$ into the eigenstate that we label $\lvert -3/2\rangle$. This component differs from $\lvert -1/2\rangle$ by $\Delta m_\mathrm{S} = 2$ and is reached by two linear vertices, so that $W \propto g_\perp^2 \sin\theta$, with the mixing angle $\theta$ defined above. $M_2$ therefore requires at least one of the cubic Zeeman terms, and it vanishes only when both are switched off. We have verified this directly in Supplementary Material Note~S3. 


\subsection{Dark states and Autler-Townes splitting at the crossings of driven transitions}
Anticrossings appear at multiple combinations of magnetic field and drive frequency, see Fig.~\ref{fig:fig_2}b and c. It is important to stress that these anticrossings occur between transition lines rather than between the underlying eigenenergies. Whenever two driven transitions become resonant at the same field and frequency and share a common level, three states are addressed at once. Ordered by energy, they form a ladder ($\Xi$), a $\Lambda$ or a V configuration (Figs.~\ref{fig:fig_2}d--h). Energy conservation then makes the transition between the two outer states, which closes the triangle. This transition is typically not allowed or not visible due to equal population of the outer states. However, the three lines in Fig.~\ref{fig:fig_2}a, correspond to the two driven transitions and the effective transition between the outer states, crosses at a single point. Furthermore, if the two legs absorb $n_1$ and $n_2$ photons, the outer transition is resonant through its $(n_1+n_2)$-photon replica in a ladder and through its $\lvert n_1-n_2\rvert$-photon replica in a $\Lambda$ or V configuration. For example, the one-photon $\varepsilon$ and $\beta$ lines cross at X, while  two-photon line $\zeta/2$ passes through this point as well, see Figs.~\ref{fig:fig_2}a and d. Furthermore, the two photon $\beta/2$ and three photon $\delta/3$ lines cross at $Z$ point which is also passes through by the one-photon line $\alpha$, see Fig.~\ref{fig:fig_2}a and e.

For $n_1 = n_2$ in a V or $\Lambda$ configuration the outer states are degenerate, which is the situation at the GSLACs. In the frame rotating with the drive, the three configurations are described by the same three-level Hamiltonian (Supplementary Material Note~S4). At exact two-photon resonance, one superposition of the two outer states does not couple to the shared level, because the two transition amplitudes into the shared level cancel. This superposition is the dark state~\cite{arimondo_coherent_1996, fleischhauer_electromagnetically_2005}. The only difference for a ladder is that its two-photon detuning is the sum $\Delta_1 + \Delta_2$ of the two single-photon detunings rather than their difference. Whether this produces coherent population trapping in our maps depends on where the dark state lies. If it overlaps with the initial state $\rho_{\pm 1/2}$, part of the population is trapped and the expected transfer is suppressed. If it lies in a subspace that carries no initial population, the crossing instead shows the dressed-state (Autler-Townes) splitting of the shared level. In the following, we discuss five such crossings resolved in Figs.~\ref{fig:fig_2}a and b. Calculated from the static spectrum, they lie at $49.96$~G and $219.2$~MHz ($X$), $15.95$~G and $22.4$~MHz ($Y$), $26.74$~G and $74.9$~MHz ($Z$), $12.09$~G and $33.9$~MHz ($P_\gamma$), and $23.43$~G and $65.7$~MHz ($Q_\varepsilon$). 

The $X$ crossing (Fig.~\ref{fig:fig_2}d) occurs at the intersection of the $\beta$ and $\varepsilon$ lines, where the energy of the $+1/2 \leftrightarrow +3/2$ transition equals that of the $-3/2 \leftrightarrow +1/2$ transition. In energy order the three levels form a ladder, $\lvert -3/2\rangle < \lvert +1/2\rangle < \lvert +3/2\rangle$, with the shared level $\lvert +1/2\rangle$ in the middle, and the third side of the triangle is the two-photon replica $\zeta/2$ of the $\Delta m_\mathrm{S} = 3$ transition between the two outer states. The dark state lies in the $m_\mathrm{S} = \pm 3/2$ subspace, which carries no initial population, so the initial state is not trapped at $X$. What remains is the dressing of the shared level: a scan through the crossing resolves two components instead of one, an Autler-Townes splitting. With the Rabi frequencies of the two legs at $B_x = 4$~G, $\Omega_\beta \approx 9.5$~MHz and $\Omega_\varepsilon \approx 2.4$~MHz, the splitting is about $3.5$~G in magnetic field (Supplementary Material Note~S4). The fine grid simulation of this region is shown in Fig.~\ref{fig:fig_2}j.

The $Y$ crossing (Fig.~\ref{fig:fig_2}e) occurs at the intersection of the $\gamma$ ($-1/2 \leftrightarrow -3/2$) and $\varepsilon$ ($-3/2 \leftrightarrow +1/2$) lines. In energy order it is also a ladder, $\lvert -1/2\rangle < \lvert -3/2\rangle < \lvert +1/2\rangle$, with the shared state $\lvert -3/2\rangle$ in the middle, and the third side is the two-photon replica $\alpha/2$ between the two outer states. Here the dark superposition is formed within the $m_\mathrm{S} = \pm 1/2$ subspace. Because the initial state $\rho_{\pm 1/2}$ lies entirely inside this subspace, half of it is in the dark state and never reaches $\lvert -3/2\rangle$, and since the observable projects onto $m_\mathrm{S} = \pm 3/2$, the crossing appears as a dark spot, shown on a fine grid in Fig.~\ref{fig:fig_2}k.

The $Z$ crossing (Fig.~\ref{fig:fig_2}f and l) demonstrates that the same mechanism operates between multiphoton transitions. Here the $\delta/3$ three-photon process ($-1/2 \rightarrow +3/2$) crosses the $\beta/2$ two-photon process ($+1/2 \rightarrow +3/2$), and the two share the upper level $\lvert +3/2\rangle$, forming a multiphoton $\Lambda$ scheme whose third side is the single-photon $\alpha$ transition between the two lower states ($3\nu = \nu_\delta$ and $2\nu = \nu_\beta$ imply $\nu = \nu_\alpha$). The dark state again lies in the $m_\mathrm{S} = \pm 1/2$ subspace, so the trapping argument of $Y$ applies, with a lower contrast because the two multiphoton legs have very different strengths. Coherent population trapping therefore survives the step from single-photon to multiphoton driving, which considerably widens the parameter space in which dark states can be engineered in this system.

Finally, the $P_\gamma$ and $Q_\varepsilon$ crossings (Fig.~\ref{fig:fig_2}g and m) arise where an ordinary transition line meets one of the frequency-independent $M$ features. At $P_\gamma$ the levels $\lvert +1/2\rangle$ and $\lvert -3/2\rangle$ are degenerate, and both are reached from the lower level $\lvert -1/2\rangle$ at the same frequency, by $\gamma$ and by $\alpha$. This is a true V scheme with the shared lower level $\lvert -1/2\rangle$ and legs $\gamma$ and $\alpha$. At $Q_\varepsilon$ the levels $\lvert -1/2\rangle$ and $\lvert -3/2\rangle$ are degenerate, and both are connected to the upper level $\lvert +1/2\rangle$ at the same frequency, by $\alpha$ and by $\varepsilon$. This is a true $\Lambda$ scheme with the shared upper level $\lvert +1/2\rangle$ and legs $\varepsilon$ and $\alpha$. In both cases the third side of the triangle connects the degenerate pair, and it is exactly the zero-frequency transition whose Floquet resonance is $M_1$ or $M_2$. The dark state is a superposition of the degenerate pair, which overlaps with the initial state by an amount set by the ratio of the two Rabi frequencies. These two crossings are of particular interest for control because their two-photon condition is fixed by the static degeneracy alone. At the GSLAC it holds for every drive frequency, and the frequency only decides whether the two legs are resonant, so the scheme can be switched on and off with the drive frequency without moving the magnet. In the language of the previous section, they are the points at which the second-order Floquet description of the $M$ features breaks down, because $\hbar\omega$ becomes resonant with one of the intermediate levels in the denominator of Eq.~\ref{eq:Weff}. A more detailed treatment of the ladder, $\Lambda$ and V schemes, including the explicit form of the dark states, the two-photon resonance conditions and the dependence of the trapping efficiency on the drive amplitude, is presented in Supplementary Material Note~S4.

\begin{figure*}[t]
    \centering
    \includegraphics[width=0.8\textwidth]{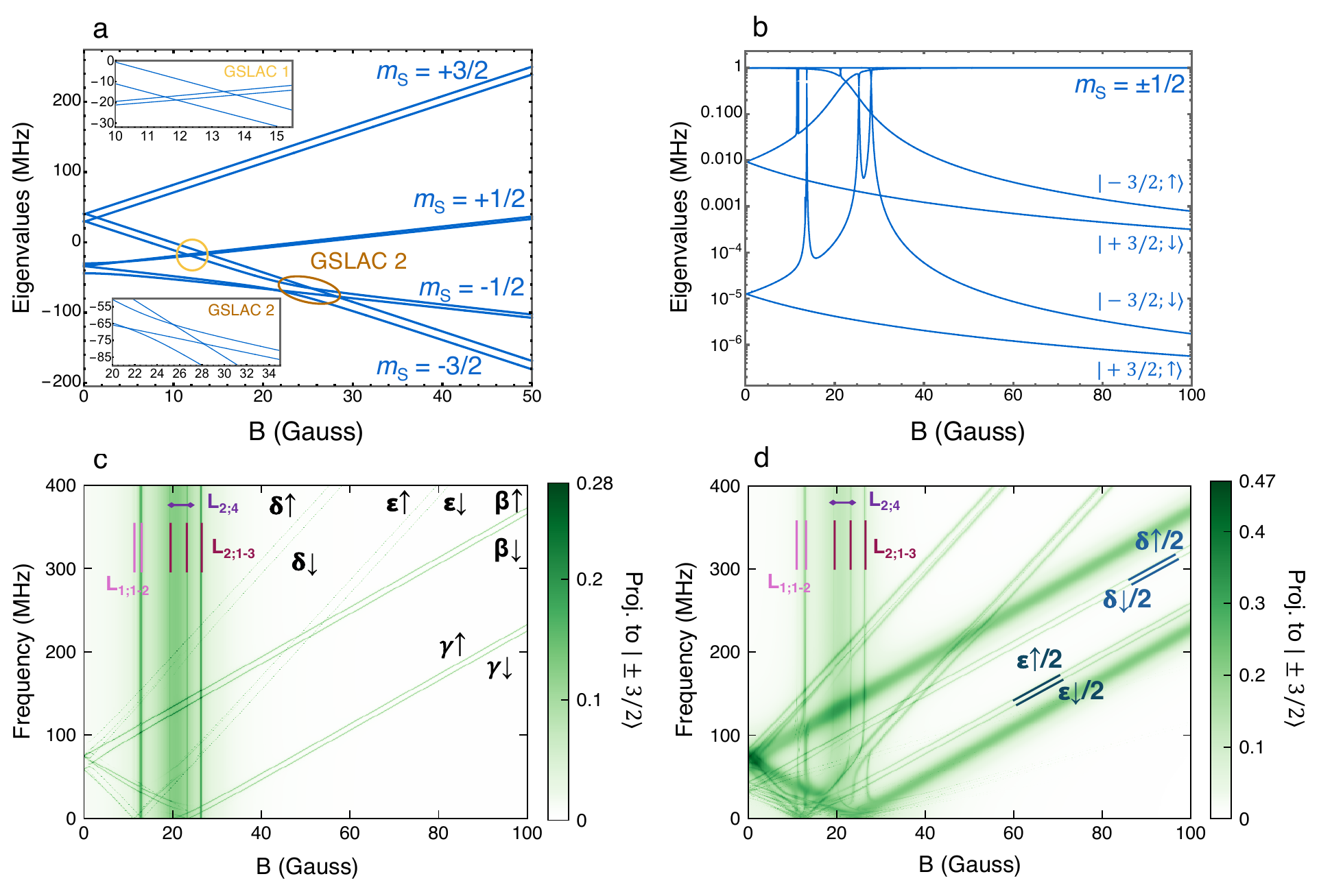}
    \caption{\small\textbf{Coupling to a single $^{29}$Si nuclear spin.}
    \textbf{a} Eigenvalues of the V2 center coupled to one second-neighbour $^{29}$Si nucleus with $A_{zz} = 8.30$~MHz. Insets resolve the two level crossing regions
    \textbf{b} Calculated $m_\mathrm{S} = \pm 1/2$ content of each eigenstate on log scale. Away from the crossings the four nominally $\pm 3/2$ states are almost pure and span six orders of magnitude, whereas at the subcrossing fields sharp resonances bring the mixing up to order unity.
    \textbf{c} Projection onto $m_\mathrm{S} = \pm 3/2$ at the drive amplitude $B_x = 0.2$~G. Every transition is a doublet, and frequency-independent L features appear at the subcrossing fields. At this low amplitude the drive induced $M$ features are negligible, so the vertical features in \textbf{c} are hyperfine related.
    \textbf{d} The same at $B_x = 4$~G, which also resolves the hyperfine structure of the two-photon replicas, with half the splitting of the single-photon doublets.}
    \label{fig:fig_3}
\end{figure*}

\subsection{Coupling to nuclear spins}
In the analysis above the nuclear spin environment was deliberately omitted in order to isolate the physics of the driven electron spin. In natural-abundance SiC, however, $4.7\%$ of the silicon and $1.1\%$ of the carbon sites carry an $I = 1/2$ nucleus, and the hyperfine interaction reshapes the spectrum, particularly near the GSLACs. We therefore extend the Hilbert space by one, two and three nuclear spins, using hyperfine tensors obtained from first-principles calculations for the V2 center~\cite{viktor_V1V2_id}. We consider $^{29}$Si rather than $^{13}$C because of the occupation statistics. All twelve second-neighbour silicon sites of V2 couple with about $8.4$~MHz, as known from EPR~\cite{viktor_V1V2_id}, and the three most strongly coupled sites of our \textit{ab initio} database\cite{hesselmeier_measuring_2024, ivady_hyperfine_database}, all on this shell, have $A_{zz} = 8.30$, $7.60$ and $7.60$~MHz, so the coupling does not drop after the first few sites of this shell. With $p = 4.7\%$, the probability that exactly one of the twelve sites carries a $^{29}$Si is $33\%$, the probability of at least two is $11\%$ and of at least three is $1.6\%$. A nearest-neighbour $^{13}$C, with four sites and $p = 1.1\%$, occurs in only $4.3\%$ of defects. Configurations with one, two and three $^{29}$Si therefore cover the cases that are likely to be met, and this, rather than a decay of the coupling, is the reason for restricting the model to $N \leq 3$. The occupation statistics and the hyperfine tensors used are given in Supplementary Material Note~S5.

Figure~\ref{fig:fig_3}a shows the eigenvalues of the V2 center coupled to a single $^{29}$Si nuclear spin. Every electron-spin level is now a doublet, $\lvert m_\mathrm{S} \rangle \rightarrow \lvert m_\mathrm{S}; \uparrow \rangle, \lvert m_\mathrm{S}; \downarrow \rangle$, split by approximately by the $A_{zz}$ component of the hyperfine tensor. As a consequence, each of the two original energy level crossings (GSLAC-1 and GSLAC-2) fragments into four subcrossings, as resolved in the insets. Crucially, these are no longer exact crossings, the off-diagonal components of the hyperfine tensor mix the participating states and open avoided crossings whose gaps depend on which combination of $\Delta m_\mathrm{S}$ and $\Delta m_\mathrm{I}$ is involved.

The two insets of Fig.~\ref{fig:fig_3}a also show how the subcrossings are evolve in magnetic field.  At GSLAC-1 the four subcrossings lie between $11.10$ and $13.04$~G and group into two pairs, each spanning less than $0.3$~G, with gaps between $68$~kHz and about $2.3$~MHz. At GSLAC-2 three subcrossings, at $19.38$, $23.30$ and $26.41$~G, have gaps of $0.13$ to $0.54$~MHz, while the fourth, the flip-flop pair $\lvert -1/2; \downarrow \rangle$, $\lvert -3/2; \uparrow \rangle$, is coupled directly by the hyperfine interaction with about $7$~MHz. Its gap, of order $14$~MHz around $20.7$~G, keeps the two states mixed over a field range of about $9$~G instead of a single point. This distinction carries directly into the driven spectra discussed next.

The composition of the eigenstates  are quantified in Fig.~\ref{fig:fig_3}b, which plots the $m_\mathrm{S} = \pm 1/2$ content of each nominally $m_\mathrm{S} = \pm 3/2$ state as a function of magnetic field on a logarithmic scale. Away from the crossings this content is small and decreases monotonically with field, spanning six orders of magnitude between the most strongly mixed state, $\lvert -3/2; \uparrow \rangle$, and the least mixed one, $\lvert +3/2; \uparrow \rangle$. Near the GSLAC fields, however, sharp resonances bring the mixing up to order unity. The nominally pure $m_\mathrm{S} = \pm 3/2$ states acquire a substantial $m_\mathrm{S} = \pm 1/2$ admixture, and vice versa. This is the regime in which hyperfine-driven nuclear-spin polarisation and electron-to-nuclear state transfer become efficient~\cite{ivady_theoretical_2015}.

Figure~\ref{fig:fig_3}c shows the RF frequency-magnetic field map obtained at a low drive amplitude of $0.2$~G. Two effects are immediately apparent. First, every electronic transition is now a doublet, with the pairs remaining strictly parallel since the nuclear spin does not alter the electronic $g$ factors. Second, a set of frequency-independent vertical features appears at the GSLAC fields. These are a direct consequence of the hyperfine coupling. At the subcrossings the interaction mixes the participating states, so the nominally pure $m_\mathrm{S} = \pm 1/2$ states acquire $m_\mathrm{S} = \pm 3/2$ content and contribute to the observable irrespective of the drive frequency. We label them L$_1$ and L$_2$ according to which crossing they belong to. The L features are static, they appear even without any drive, because near a subcrossing the initial state $\rho_{\pm 1/2}$ is not an eigenstate and oscillates into the $m_\mathrm{S} = \pm 3/2$ manifold with the frequency of the gap. Their visibility, however, depends on the polarization of the nuclear spin, which was unpolarized in our simulations. The L features must be distinguished carefully from the $M$ features of Fig.~\ref{fig:fig_2}. Both are vertical in the $(B,\nu)$ plane, but $M$ originates from the drive and scales as $B_x^2$, whereas L originates from the static hyperfine interaction. At $0.2$~G the Floquet coupling behind the $M$ features is negligible, so the vertical features of Fig.~\ref{fig:fig_3}c are hyperfine related. At $4$~G (Fig.~\ref{fig:fig_3}d) the $M$ features appear in addition at the same fields, thus their contribution is not separable.

The pattern of L lines follows the structure of the subcrossings described above. At GSLAC-1 all four subcrossings contribute, but the members of each pair are only $0.2$ to $0.26$~G apart, about the field step size of our scan ($0.2$~G), so each pair merges into a single observed feature. L$_1$ therefore appears as the two lines L$_{1;1}$ and L$_{1;2}$ rather than as four. At GSLAC-2 the four subcrossings are more widely spaced, and three of them are resolved as the sharp lines L$_{2;1}$ to L$_{2;3}$. The fourth, L$_{2;4}$, is qualitatively different. It is the directly coupled flip-flop pair, whose large gap keeps the two states hybridised over about $9$~G around $20.7$~G. It appears in the map as a broad band rather than a line, and its width is not a resolution effect but a direct image of the field range over which the two levels stay mixed.
The relative intensity of the L features is set by the selection rules of the hyperfine mixing, which are derived in Supplementary Material Note~S6 and Note~7.

Performing the simulation at a drive amplitude of $4$~G (Fig.~\ref{fig:fig_3}d) resolves the hyperfine structure of the multiphoton lines. The two-photon replicas split into $\delta\!\uparrow\!/2$, $\delta\!\downarrow\!/2$, $\varepsilon\!\uparrow\!/2$ and $\varepsilon\!\downarrow\!/2$, with a splitting half that of the corresponding single-photon doublets, as expected for a resonance condition scaled by the photon number. This scaling is useful in practice, because it allows the nuclear spin state to be read out on a two-photon line at half the microwave frequency while retaining an unambiguous assignment.

\begin{figure*}[t]
    \centering
    \includegraphics[width=\textwidth]{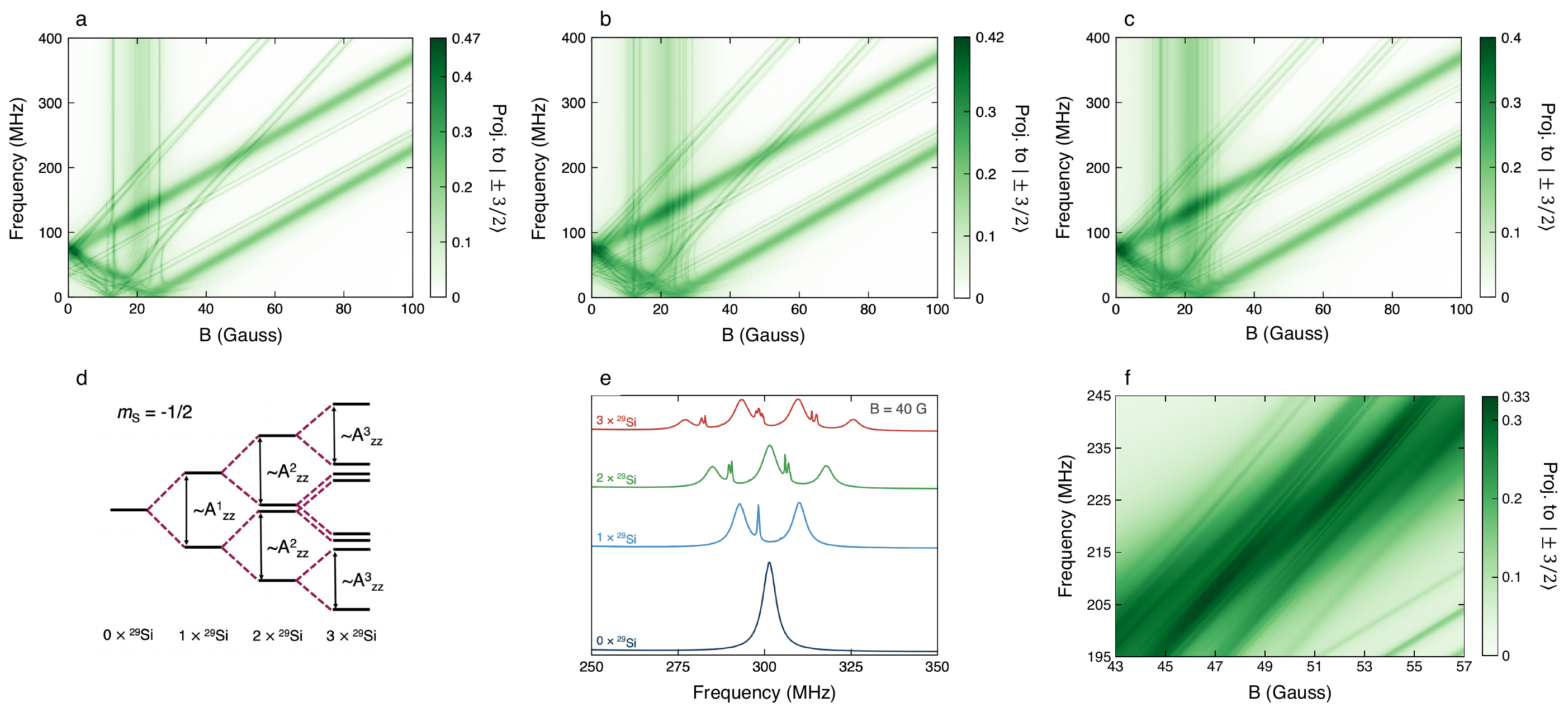}
    \caption{\small\textbf{Several coupled nuclear spins.}
    \textbf{a}-\textbf{c} Projection onto $m_\mathrm{S} = \pm 3/2$ with one, two and three $^{29}$Si nuclear spins at $B_x = 4$~G, nuclear spins in a thermal state.
    \textbf{d} Level splitting produced by adding nuclear spins, drawn for $m_\mathrm{S} = -1/2$. Each $I = 1/2$ nucleus splits every level into two by an amount set by its $A_{zz}$, so $N$ nuclei give $2^N$ components per electronic transition.
    \textbf{e} Frequency cuts through the $\delta$ transition at $B = 40$~G and $B_x = 4$~G, offset vertically, for $N = 0$ (bottom) to $N = 3$ (top) coupled $^{29}$Si nuclear spins. The single power-broadened line of the bare defect splits into a doublet separated by $2A_{zz}$, and then into progressively richer multiplets. The narrow peaks are $\delta$ components with a nuclear spin flip, which are allowed only through the non-secular hyperfine interaction and remain narrow because of their small matrix element (Supplementary Material Note~S6).
    \textbf{f} Projection onto $m_\mathrm{S} = \pm 3/2$ with three $^{29}$Si nuclear spins at $B_x = 4$~G, nuclear spins in a thermal state, around the $X$ crossing.}
    \label{fig:fig_4}
\end{figure*}

Adding further nuclear spins multiplies this structure in a systematic way, as illustrated in Fig.~\ref{fig:fig_4}. Each additional $I = 1/2$ nucleus doubles the dimension of the Hilbert space and splits every existing level into two, by an amount governed by the $A_{zz}$ component of that nucleus (Fig.~\ref{fig:fig_4}d). With $N$ nuclei each electronic transition therefore splits into $2^N$ components. Since all second-neighbour silicon sites couple with similar strength, many of these components nearly coincide, and the multiplet is close to binomial, and the differences between the individual tensors (Supplementary Material Note~S5) only split the groups slightly.


Figure~\ref{fig:fig_4}e makes the cascade quantitative on frequency cuts through the $\delta$ transition at $B = 40$~G. For $N = 0$ the cut is a single power-broadened line centered at $301.6$~MHz. For $N = 1$ it is a doublet whose separation, $2A_{zz}$, returns the hyperfine constant of the coupled site directly. The additional narrow peak is a weak nuclear-spin-flip component of $\delta$ (Supplementary Material Note~S6). For $N = 2$ and $N = 3$ the multiplet becomes a nearly binomial triplet and quartet, as expected for sites with similar $A_{zz}$. The overall envelope broadens with each added nucleus while the integrated intensity is redistributed over more components. This is the practical limit of the approach, each additional nucleus lowers the contrast of an individual component, so resolving the register requires either a narrower intrinsic linewidth or operation on a transition, such as $\delta$, whose steep slope separates it from the rest of the spectrum.

The same trend is visible in the full maps computed with one, two and three nuclear spins (Fig.~\ref{fig:fig_4}a-c). All components belonging to a given fundamental transition retain the same slope, which provides an unambiguous way to group them. What changes with $N$ is the density of lines and, near the GSLAC fields, the number of frequency-independent features, which proliferate as each subcrossing itself fragments. Already at $N = 3$ the region below $40$~G is densely covered by resonances, so that the driven V2 center with a handful of nuclear spins realises a spectrally rich, strongly connected quantum system within a magnetic field window of only a few tens of Gauss.

Figure~\ref{fig:fig_4}f shows the region of the $X$ crossing (cf. Fig.~\ref{fig:fig_2}i) with three $^{29}$Si nuclear spins. Away from the GSLACs the hyperfine interaction mixes the nuclear spin states only weakly, so $m_\mathrm{I}$ remains a good quantum number and the strong components of $\beta$ and $\varepsilon$ conserve it. A ladder at $X$ therefore forms only between the $\beta$ and $\varepsilon$ components of the same nuclear configuration, which share the level $\lvert +1/2; m_\mathrm{I}\rangle$, while components that belong to different configurations cross without interacting. The hyperfine shifts of the two legs, $\sum_k A_{zz}^{(k)} m_{\mathrm{I},k}$ for $\beta$ and twice this value for $\varepsilon$, move the crossing field but nearly cancel in the crossing frequency, so the single $X$ crossing of the bare defect is replicated along an almost horizontal line at about $219$~MHz, at fields between about $46$ and $54$~G for the eight nuclear configurations.

A nearest-neighbour $^{13}$C is a different case and not simply a scaled version of the $^{29}$Si one. Its couplings, about $80.4$~MHz for C$_\mathrm{Ia}$ and $37.0$~MHz for C$_\mathrm{Ib}$, are comparable to the zero-field splitting $2D = 70$~MHz, so the hyperfine interaction is no longer a perturbation of the quartet structure and reorganises the level crossings themselves. A proper analysis of this case is beyond the scope of this work, and Supplementary Material Note~S7 shows the corresponding map for reference.

\section{Discussion}

The simulations presented here map the response of the V2 center to microwave driving in the low-field regime and show that this response is considerably richer than the standard two-level, rotating-wave picture suggests. Read as a control problem, they add four channels to the toolbox of the silicon vacancy that are not available in a conventional single-quantum treatment.

The first is the multiphoton ladder. The cubic Zeeman terms are not a small correction but a qualitative change. They open the $\Delta m_\mathrm{S} = \pm 2$ channels $\delta$ and $\varepsilon$, they renormalise the $m_\mathrm{S} = \pm 3/2$ $g$ factor to $g_\mathrm{eff} = 2.090$, and through the static $S_\pm^3$ mixing they open the strongest hyperfine gap at GSLAC-1. Any quantitative model of a silicon vacancy at low field must include them. On top of the single-photon lines, the two- and three-photon replicas give every pair of levels several alternative drive frequencies, $\nu_1/n$, with an intensity hierarchy fixed by the number of cubic vertices each process needs. In practice this means that the frequency at which a gate is performed becomes a design choice rather than a constraint imposed by the spectrum.

The second is the pair of zero-photon Floquet resonances $M_1$ and $M_2$. Assigning them to the $n = 0$ branch of the Floquet resonance condition explains why they are vertical in the $(B,\nu)$ plane, why they appear only at high amplitude and why they fade at high frequency, and it also turns them into a channel with specific properties. Because the hybridisation does not require matching a frequency to a transition, transfer through an $M$ feature does not depend on the drive frequency and is controlled by the amplitude, which is attractive for the $\Delta m_\mathrm{S} = \pm 2$ pair at GSLAC-1. The price is that the feature is only a fraction of a Gauss wide, so the frequency tolerance is traded for a tight tolerance on the static field. Because the two features have different selection rules, they also carry information on the cubic Zeeman terms: $M_1$ needs only the linear drive, while $M_2$ requires at least one of the cubic terms, as confirmed by simulations in which $g_{3\parallel}$ and $g_{3\perp}$ are switched off separately. The position of $M_2$ is set by the static term $g_{3\parallel}$ and its strength by both terms, so $M_2$ is a spectroscopic handle on the cubic Zeeman interaction, which is otherwise known only through combined fit parameters with large uncertainties.

The third is the family of dark states. Wherever two driven transitions share a level, three states are addressed at once, forming a ladder, $\Lambda$ or V configuration, and the replica of the transition between the two outer states becomes resonant at the same point. When the dark state overlaps with the initial state, coherent population trapping suppresses the expected signal. We observe this for the single-photon ladder $Y$, for the crossings with a frequency-independent Floquet feature ($P_\gamma$, $Q_\varepsilon$) and, notably, for a pair of multiphoton processes ($Z$). At $X$ the dark state lies in the unpopulated $m_\mathrm{S} = \pm 3/2$ subspace and the crossing shows an Autler-Townes splitting instead. For $Y$ and $Z$ the dark state is formed inside the $m_\mathrm{S} = \pm 1/2$ subspace, exactly the subspace that optical pumping cannot resolve~\cite{park_mechanism_2024, tahara_quantum_2025}, so these crossings offer a route to preparing and detecting coherences that are otherwise optically inaccessible. At $P_\gamma$ and $Q_\varepsilon$ the two-photon condition is fixed by the static degeneracy and holds at any drive frequency, so the scheme can be switched with the drive frequency at a fixed magnetic field. Conversely, the same physics is a systematic error source for any protocol that assumes independent, additive resonances, for instance in multi-frequency or duplex-qubit operation.

The fourth is the hyperfine channel at the GSLACs. The frequency-independent L features are direct spectroscopic signatures of hyperfine-induced eigenstate mixing, and their number and visibility are a fingerprint of which tensor components connect the crossing states. This makes the low-field map a sensitive probe of the local nuclear environment: the pattern of L lines and of transition multiplets encodes both the number of coupled nuclei and the anisotropy of their hyperfine tensors, information that is hard to obtain otherwise for weakly coupled spins. In the opposite direction, the same mixing is the mechanism that enables hyperfine-mediated nuclear-spin control and polarisation without a dedicated radio-frequency drive, an attractive simplification for nuclear-spin registers~\cite{parthasarathy_scalable_2023, hesselmeier_high-fidelity_2024, lai_single-shot_2024}.

These results also carry implications for sensing. The GSLAC features are narrow in magnetic field and sit at only a few tens of Gauss, a regime already exploited for all-optical magnetometry and thermometry with silicon vacancies~\cite{kraus_magnetic_2014, simin_all-optical_2016, anisimov_optical_2016, degen_quantum_2017}, where the level anticrossings are detected in photoluminescence without any radio-frequency drive. The multiphoton, Floquet and dark-state features identified here add further, independently tunable operating points in the $(B,\nu)$ plane, and the strong electron-nuclear mixing at the crossings is a natural resource for entanglement-enhanced protocols in which nuclear spins act as ancillae~\cite{soykal_quantum_2017}. At the same time, our results caution that in the very same region the spectrum is dense, so spectral crowding and unintended dark states must be accounted for in protocol design.


Finally, we note that the combination of properties uncovered here, a high-dimensional and strongly connected Hilbert space, a non-linear response to drive amplitude, multiple simultaneously addressable transitions and a tunable coupling to a small nuclear-spin register, is close to what is required of the physical substrate of a quantum reservoir~\cite{fujii_harnessing_2017, ghosh_quantum_2019, mujal_opportunities_2021}. A driven V2 center with a few coupled nuclear spins provides, in a single defect and at modest magnetic field, precisely the rich input-output dynamics that reservoir computing schemes rely on. Exploring this connection quantitatively is a natural continuation of the present work.

During the preparation of the present manuscript, a related experimental and theoretical study by Fehr \textit{et al.}~\cite{fehr_room_2026} reported room-temperature multiphoton optically detected magnetic resonance and double-quantum enhanced sensing with V2 centers in isotopically purified 4H-SiC. The multiphoton and double-quantum resonances observed in that experiment confirm the corresponding features of our simulations.

\section{Methods}

\paragraph{Spin Hamiltonian and parameters.} Writing out the terms of Eq.~\ref{eq:full_hamiltonian} explicitly,
\begin{widetext}
\begin{align}
    \hat{H}_{\text{full}} &=
    \underbrace{ D \left( S_z^2 - \tfrac{5}{4} \hat{1} \right) }_{\hat{H}_\text{ZFS}}
    + \underbrace{ g_\parallel \mu_B B_z S_z + g_\perp \mu_B B_x(t) S_x }_{\hat{H}_\text{Zee; lin}^{(e^-)}} \nonumber \\
    &\quad + \underbrace{ g_{3\parallel} \mu_B B_z \frac{S_+^3 - S_-^3}{4i}
        + g_{3\perp} \mu_B B_x(t) \frac{\{S_+^2, S_z \} - \{S_-^2, S_z \}}{2i} }_{\hat{H}_\text{Zee; non-lin}^{(e^-)}} \nonumber \\
    &\quad + \sum_{i=1}^{N} \Big(
        \underbrace{ -\, g_N^{(i)} \mu_N \vec{B}(t) \cdot \vec{I}^{(i)} }_{\hat{H}_\text{Zee}^{(\text{nuc},i)}}
        + \underbrace{ \vec{S} \cdot \hat{A}^{(i)} \cdot \vec{I}^{(i)} }_{\hat{H}_\text{hyp}^{(e^--\text{nuc},i)}} \Big),
\label{eq:full_expanded}
\end{align}
\end{widetext}
with $\vec B(t) = (B_x(t), 0, B_z)$, $B_x(t) = B_x\cos(2\pi\nu t)$ and the symmetrised product $\{\hat X, \hat Y\} = (\hat X\hat Y + \hat Y\hat X)/2$ of Simin \textit{et al.}~\cite{simin_all-optical_2016}. Both cubic operators carry the factor $1/i$, which makes them Hermitian.
The V2 center was treated as a closed quantum system with total electron spin $S = 3/2$ and axial zero-field splitting $2D = 70$~MHz ($E = 0$). The linear electron $g$ factors were set to the free electron value, $g_{\parallel} = g_{\perp} = 2.0023$.


\paragraph{Hyperfine tensors.} Hyperfine tensors of the surrounding $^{29}$Si and $^{13}$C nuclei were taken from first-principles calculations performed with the HSE06 hybrid functional in a $1536$-atom supercell, including core-polarisation corrections within the projector augmented wave method~\cite{szasz_hyperfine_2013, takacs_accurate_2024}, available in the hyperfine database of our group\cite{hesselmeier_measuring_2024, ivady_hyperfine_database}. We use the three most strongly coupled $^{29}$Si sites of the database, all on the second-neighbour shell: site 26 ($2.985$~\AA{} from the vacancy) for $N = 1$, sites 26 and 49 ($2.935$~\AA) for $N = 2$, and sites 26, 49 and 37 ($2.977$~\AA) for $N = 3$. Site 26 has $A_{xx} = 8.455$, $A_{yy} = 8.144$, $A_{zz} = 8.297$, $A_{xy} = 0.278$, $A_{xz} = 0.045$ and $A_{yz} = -0.160$~MHz, and all three tensors are listed in Supplementary Material Note~S5. Nuclear spins were initialised in a fully mixed state.

\paragraph{Numerical simulations.} The time evolution of the density operator under the full time dependent Hamiltonian was computed exactly, without the rotating-wave approximation, so that counter-rotating and multiphoton contributions are retained. All maps that contain the cubic drive term (Figs.~\ref{fig:fig_1}d--f, \ref{fig:fig_2}a, b, i--k, \ref{fig:fig_3}c, d and \ref{fig:fig_4}a--c, e, f) were computed with our inhouse code, Budapest Open Open-Quantum Dynamics (BOOQD), on the Komondor supercomputer (KIFÜ), with $g_{3\perp} = 0.2$ in the convention above, a fixed time step of $5\times 10^{-5}~\mu$s, and the time average taken between $0$ and $5~\mu$s. No relaxation or dephasing terms were included. The full $(B,\nu)$ maps use $500 \times 500$ points, $B = 0$ to $100$~G in steps of $0.2$~G and $\nu = 0.8$ to $400$~MHz in steps of $0.8$~MHz (the old map of Fig.~\ref{fig:fig_1}c starts at $\nu = 0$). The fine grid maps of Fig.~\ref{fig:fig_2}i--k use $500 \times 500$ points over $43$--$57$~G and $195$--$245$~MHz ($X$), $9.5$--$22.5$~G and $0.09$--$45$~MHz ($Y$), and $21$--$33$~G and $55$--$95$~MHz ($Z$). The cuts of Fig.~\ref{fig:fig_4}e are taken at $B = 40$~G with $1000$ frequencies between $250$ and $350$~MHz ($0.1$~MHz steps).

\paragraph{Observables.} For each point of the $(B,\nu)$ grid the projection onto the target subspace was averaged over the evolution time from $t = 0$ to $5~\mu$s, which is what is plotted in the maps. Two observables are used: the time-averaged projection onto the $m_\mathrm{S} = \pm 3/2$ subspace, $\langle P_{\pm 3/2}\rangle$, for systems initialised in $\rho_0 = \rho_{\pm 1/2}$, and the deviation from the initial state, $1 - \langle -1/2\rvert\rho\lvert -1/2\rangle$, for systems initialised in $\rho_0 = \rho_{-1/2}$. The colour scale of every map is linear and is saturated below the maximum of the underlying data, so that the weak multiphoton features remain visible, and the saturation values are given in the figure captions.

\section*{Data availability}

The main data supporting the findings of this study are available within the paper and its Supplementary Material. The simulated maps will be deposited at Zenodo (DOI). Further numerical data are available from the authors upon reasonable request.

\section*{Code availability}

BOOQD is available at ... (to be released).

\begin{acknowledgments}

This project was funded by the European Commission within Horizon Europe projects (Grant Nos.\ 101156088, 101129663, and 101159646). We acknowledge KIFÜ (Governmental Agency for IT Development, Hungary) for awarding us access to the Komondor HPC facility, on which the BOOQD simulations were run. The earlier computations were enabled by resources provided by the National Academic Infrastructure for Supercomputing in Sweden (NAISS) and the Swedish National Infrastructure for Computing (SNIC) at NSC (Tetralith), partially funded by the Swedish Research
Council through grant agreements no. 2022-06725 and no. 2018-05973.
\end{acknowledgments}

\section*{Competing interests}

The authors declare no competing interests.

\section*{Author contributions}

A.T. carried out the calculations and the data analysis. All authors contributed to the discussion of the results. A.T. and V.I. wrote the manuscript. The work was supervised by V.I. 


\bibliography{references}

\end{document}


\title{Supplementary Material for\\ ``Advanced microwave control of the V2 center in 4H-SiC: multiphoton ladders, Floquet resonances and dark states''}

\author{Adalbert Tibi\'assy}
\affiliation{Department of Physics of Complex Systems, E\"otv\"os Lor\'and University, Egyetem t\'er 1-3, H-1053 Budapest, Hungary}
\affiliation{MTA--ELTE Lend\"{u}let ``Momentum'' NewQubit Research Group, P\'azm\'any P\'eter s\'et\'any 1/A, H-1117 Budapest, Hungary}

\author{Roland Weiszm\"{u}ller}
\affiliation{Department of Physics of Complex Systems, E\"otv\"os Lor\'and University, Egyetem t\'er 1-3, H-1053 Budapest, Hungary}
\affiliation{MTA--ELTE Lend\"{u}let ``Momentum'' NewQubit Research Group, P\'azm\'any P\'eter s\'et\'any 1/A, H-1117 Budapest, Hungary}

\author{L\'{a}szl\'{o} Oroszl\'{a}ny}
\affiliation{Department of Physics of Complex Systems, E\"otv\"os Lor\'and University, Egyetem t\'er 1-3, H-1053 Budapest, Hungary}

\author{Viktor Iv\'{a}dy}
\email{ivady.viktor@ttk.elte.hu}
\affiliation{Department of Physics of Complex Systems, E\"otv\"os Lor\'and University, Egyetem t\'er 1-3, H-1053 Budapest, Hungary}
\affiliation{MTA--ELTE Lend\"{u}let ``Momentum'' NewQubit Research Group, P\'azm\'any P\'eter s\'et\'any 1/A, H-1117 Budapest, Hungary}

\date{\today}

\maketitle

\tableofcontents
\newpage

\setcounter{section}{0}
\section{Cubic Zeeman mixing of the $m_\mathrm{S} = \pm 3/2$ states and the effective $g$ factor}
\label{sn:geff}

The static Hamiltonian of the bare V2 center, Eq.~(2) of the main text, is
\begin{equation}
\hat H_\mathrm{static} = D\left(S_z^2 - \tfrac{5}{4}\hat 1\right) + g_\parallel \mu_B B_z S_z + g_{3\parallel}\mu_B B_z \,\hat\Theta ,
\qquad
\hat\Theta = \frac{S_+^3 - S_-^3}{4i},
\label{eq:s_static}
\end{equation}
where $\hat\Theta$ is the cubic operator built from $S_\pm^3$. The factor $1/i$ and the relative minus sign make $\hat\Theta$ Hermitian. The first two terms are diagonal in the $\lvert m_\mathrm{S}\rangle$ basis, so the only source of state mixing is $\hat\Theta$, which acts only inside the two-dimensional subspace $\{\lvert +3/2\rangle, \lvert -3/2\rangle\}$, and leaves the $m_\mathrm{S} = \pm 1/2$ states untouched.

The reduced $\{\lvert +3/2\rangle, \lvert -3/2\rangle\}$ only Hamiltonian reads
\begin{equation}
\hat H_\mathrm{red} = D\,\hat 1 + \frac{3}{2}\mu_B B_z
\begin{pmatrix}
g_\parallel & -i g_{3\parallel} \\
i g_{3\parallel} & -g_\parallel
\end{pmatrix}
= D\,\hat 1 + \frac{3}{2}\mu_B B_z \left( g_\parallel \sigma_z + g_{3\parallel}\sigma_y \right).
\label{eq:s_Hred}
\end{equation}

Diagonalising Eq.~\ref{eq:s_Hred} gives the eigenvalues
\begin{equation}
E_{\pm} = D \pm \frac{3}{2}\mu_B B_z \sqrt{g_\parallel^2 + g_{3\parallel}^2}
\equiv D \pm \frac{3}{2} g_\mathrm{eff}\,\mu_B B_z ,
\qquad
g_\mathrm{eff} = \sqrt{g_\parallel^2 + g_{3\parallel}^2},
\label{eq:s_geff}
\end{equation}
and the eigenstates
\begin{equation}
\lvert \widetilde{+\tfrac{3}{2}} \rangle = \cos\theta \lvert +\tfrac{3}{2}\rangle + i\sin\theta \lvert -\tfrac{3}{2}\rangle ,
\qquad
\lvert \widetilde{-\tfrac{3}{2}} \rangle = i\sin\theta \lvert +\tfrac{3}{2}\rangle + \cos\theta \lvert -\tfrac{3}{2}\rangle ,
\label{eq:s_mixed_states}
\end{equation}
with the mixing angle
\begin{equation}
\tan 2\theta = \frac{g_{3\parallel}}{g_\parallel},
\qquad
\eta \equiv \sin\theta .
\label{eq:s_theta}
\end{equation}

Two properties of Eq.~\ref{eq:s_theta} are worth emphasising. First, $\theta$ is \emph{independent of the magnetic field}, because both the diagonal and the off-diagonal element of Eq.~\ref{eq:s_Hred} scale linearly with $B_z$. The admixture is therefore the same at zero field and at $100$~G, and it does not switch on at the crossings. Second, the mixing is small but not negligible. With $g_\parallel = 2.0023$ and $g_{3\parallel} = 0.6$\cite{simin_all-optical_2016} one obtains
\begin{equation}
\theta = 8.34^\circ, 
\qquad
g_\mathrm{eff} = 2.0903 .
\end{equation}
A $2.1\%$ population admixture is what opens the strongest hyperfine gap at GSLAC-1 (Supplementary Note~\ref{sn:hypmix}), and the $4.4\%$ increase of the $g$ factor is directly visible as a change of slope in the maps.

The cubic factors are taken from Table~I of Simin \textit{et al.}~\cite{simin_all-optical_2016}, where they enter only through the combinations $g_{3\perp} + g_{3\parallel}/2 = 0.5 \pm 0.2$ and $g_{3\perp} - g_{3\parallel}/2 = -0.1 \pm 0.4$. Solving this gives $g_{3\parallel} = 0.6 \pm 0.45$ and $g_{3\perp} = 0.2 \pm 0.22$. throughout our work, we use the central values. In Eq.~(2) of Ref.~\cite{simin_all-optical_2016} the curly brackets denote the symmetrised product, $\{A, B\} = (AB + BA)/2$, not the usual anticommutator $AB + BA$, and we use the same definition in the drive operator (main text, Eq.~4, and Supplementary Note~\ref{sn:floquet}). With the usual anticommutator, the same physical coupling corresponds to $g_{3\perp} = 0.1$. The value of $g_{3\perp}$ is compatible with zero within one standard deviation.

With $E(\pm 1/2) = -D \pm \tfrac{1}{2}g_\parallel \mu_B B$ and $E(\pm 3/2) = D \pm \tfrac{3}{2}g_\mathrm{eff}\mu_B B$, and using $\mu_B/h = 1.39962$~MHz/G and $2D = 70$~MHz, the six transition frequencies are linear in $B$ with the slopes collected in Supplementary Table~\ref{tab:slopes}.

\begin{table}[h]
\centering
\caption{Zero-field frequency and field slope of the six transitions of the V2 quartet, calculated with $g_\parallel = g_\perp = 2.0023$, $g_{3\parallel} = 0.6$, $2D = 70$~MHz. The last column gives the slope obtained when the cubic term is switched off ($g_\mathrm{eff}\to g_\parallel$).}
\label{tab:slopes}
\begin{tabular}{llccc}
\toprule
Line & Transition & $\nu(0)$ (MHz) & $\mathrm{d}\nu/\mathrm{d}B$ (MHz/G) & $\mathrm{d}\nu/\mathrm{d}B$, $g_{3\parallel}=0$ \\
\midrule
$\alpha$      & $-1/2 \leftrightarrow +1/2$ & $0$  & $2.8025$ & $2.8025$ \\
$\beta$       & $+1/2 \leftrightarrow +3/2$ & $70$ & $2.9871$ & $2.8025$ \\
$\gamma$      & $-1/2 \leftrightarrow -3/2$ & $70$ & $-2.9871 \to +2.9871$ & $\mp 2.8025$ \\
$\delta$      & $-1/2 \leftrightarrow +3/2$ & $70$ & $5.7896$ & $5.6049$ \\
$\varepsilon$ & $+1/2 \leftrightarrow -3/2$ & $70$ & $5.7896$ & $5.6049$ \\
$\zeta$       & $-3/2 \leftrightarrow +3/2$ & $0$  & $8.7768$ & $8.4074$ \\
\bottomrule
\end{tabular}
\end{table}

The two ground-state level anticrossings are the fields at which $\varepsilon$ and $\gamma$ vanish,
\begin{equation}
B_{\mathrm{GSLAC}\text{-}1} = \frac{2D}{\left(\tfrac{3}{2}g_\mathrm{eff} + \tfrac{1}{2}g_\parallel\right)\mu_B/h} = 12.091~\mathrm{G},
\qquad
B_{\mathrm{GSLAC}\text{-}2} = \frac{2D}{\left(\tfrac{3}{2}g_\mathrm{eff} - \tfrac{1}{2}g_\parallel\right)\mu_B/h} = 23.434~\mathrm{G}.
\label{eq:s_gslac}
\end{equation}
With the cubic term switched off these become $12.489$~G and $24.978$~G, so that the $S_\pm^3$ mixing shifts GSLAC-1 by $-0.40$~G and GSLAC-2 by $-1.54$~G. The shift is much larger at GSLAC-2 because the $\gamma$ slope is a \emph{difference} of two Zeeman contributions, so the relative change of $g_\mathrm{eff}$ is amplified. The ratio of the two fields is $0.516$, while the measured fields, $1.25$~mT and $2.50$~mT, give $0.503 \pm 0.005$\cite{simin_all-optical_2016, anisimov_optical_2016}. The measured ratio would be reproduced by $g_{3\parallel} \approx 0.255$, inside the error bar of the fit. With the central value $0.6$ the GSLAC related features are therefore shifted in field by up to $6\%$ with respect to experiment, without any change in their origin.

Finally, the crossings of the driven transition lines follow analytically from Supplementary Table~\ref{tab:slopes} and are listed in Supplementary Table~\ref{tab:s_crossings}.
\begin{table}[htbp]
\centering
\caption{Level crossings and the corresponding magnetic fields and driving frequencies.}
\label{tab:s_crossings}
\begin{tabular}{c l c c}
\toprule
Point & Condition & $B$ (G) & $\nu$ (MHz) \\
\midrule
$X$ & $\nu_\beta = \nu_\varepsilon$ & 49.96 & 219.2 \\
$Y$ & $\nu_\gamma = \nu_\varepsilon$ & 15.95 & 22.4 \\
$Z$ & $\nu_\delta/3 = \nu_\beta/2$ & 26.74 & 74.9 \\
$P_\gamma$ & $\nu = \nu_\gamma = \nu_\alpha$ & $B_{\mathrm{GSLAC}\text{-}1}$ & 33.9 \\
$Q_\varepsilon$ & $\nu = \nu_\varepsilon = \nu_\alpha$ & $B_{\mathrm{GSLAC}\text{-}2}$ & 65.7 \\
\bottomrule
\end{tabular}
\end{table}
All five positions agree with the simulated maps to better than the grid resolution.

The effect of the cubic term on the slopes of the transition lines is shown in Supplementary Fig.~\ref{fig:s1}. With the cubic term included, the simulated $\beta$ and $\gamma$ lines follow the analytic lines calculated with $g_\mathrm{eff}$, whereas without it they follow the smaller slope of $g_\parallel$ and fall below the same analytic lines.

\begin{figure}[h]
\centering
\includegraphics[width=\linewidth]{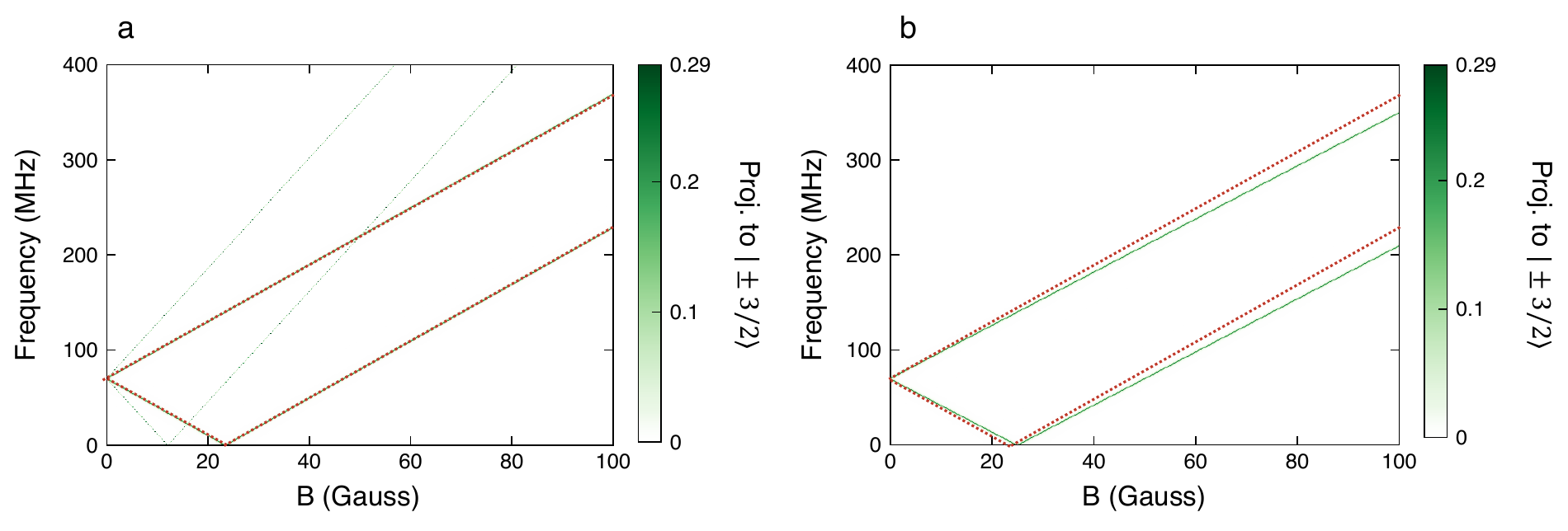}
\caption{\textbf{Effect of the cubic Zeeman term on the transition lines.} Time averaged projection onto the $m_\mathrm{S} = \pm 3/2$ subspace as a function of magnetic field and drive frequency for the bare defect at low drive amplitude. The red dotted lines are the analytic $\beta$ and $\gamma$ transition lines calculated with $g_\mathrm{eff} = 2.090$ (Supplementary Table~\ref{tab:slopes}). \textbf{a} With the cubic term included, the simulated lines coincide with the analytic lines. The faint steeper lines are the $\Delta m_\mathrm{S} = \pm 2$ transitions $\delta$ and $\varepsilon$, which are made weakly allowed by the $\pm 3/2$ mixing. \textbf{b} The same simulation with the cubic term switched off. The lines follow the slope of $g_\parallel$ and deviate increasingly from the analytic lines with growing field, by about $18$~MHz at $100$~G, and the $\delta$ and $\varepsilon$ lines are absent. The $\gamma$ line reaches zero frequency at the GSLAC-2 field, $23.43$~G in panel a and $24.98$~G in panel b. }
\label{fig:s1}
\end{figure}


\section{Line shape of the time averaged response and power broadening}
\label{sn:power}

The broadening of the resonance lines with increasing drive amplitude, visible when Fig.~1d and Fig.~1e of the main text are compared, follows from the Rabi problem of a driven two-level system. Because our simulations describe a closed system without relaxation, we derive the line shape for that case and do not use steady state Bloch equations with a dephasing rate.

Let's consider a pair of eigenstates $\lvert i\rangle$, $\lvert j\rangle$ of $\hat H_\mathrm{static}$ separated by $\hbar\omega_{ij}$ and driven at frequency $\omega$ with detuning $\Delta = \omega - \omega_{ij}$. The Rabi frequency of the pair is set by the matrix element of the drive operator,
\begin{equation}
\Omega_{ij} = \frac{1}{\hbar}\left\lvert\langle i \rvert \hat V \lvert j \rangle\right\rvert ,
\qquad
\hat V = g_\perp \mu_B B_x\, S_x + g_{3\perp}\mu_B B_x\, \hat T ,
\label{eq:s_rabi}
\end{equation}
where $B_x$ is the drive amplitude, $\hat T$ the cubic drive operator of Supplementary Note~\ref{sn:floquet} and $\lvert i\rangle$, $\lvert j\rangle$ the eigenstates of the static Hamiltonian, including the mixed states of Eq.~\ref{eq:s_mixed_states}. The effective factor $g_\mathrm{eff}$ describes only the static response along $c$ and does not enter $\Omega_{ij}$. For the $\Delta m_\mathrm{S} = \pm 2$ lines $\delta$ and $\varepsilon$ two terms contribute. One is the $g_{3\perp}$ vertex, with $\lvert\langle \pm 3/2\rvert\hat T\lvert \mp 1/2\rangle\rvert = \sqrt{3}/2$, and the other is the linear drive acting on the $\eta$ admixture of the mixed $\pm 3/2$ states. At $B_x = 4$~G and $B = 40$~G the calculated values are
\begin{equation}
\Omega_\alpha/2\pi = 11.2~\mathrm{MHz},\quad
\Omega_\beta/2\pi = \Omega_\gamma/2\pi = 9.5~\mathrm{MHz},\quad
\Omega_\delta/2\pi = \Omega_\varepsilon/2\pi = 2.4~\mathrm{MHz},
\end{equation}
where $2.4$~MHz is the sum of $1.0$~MHz from $g_{3\perp} = 0.2$ and $1.4$~MHz from the $g_{3\parallel}$ admixture. All values scale linearly with $B_x$.

In the rotating-wave approximation, a system starting in $\lvert i\rangle$ reaches the population
\begin{equation}
p_j(t) = \frac{\Omega_{ij}^2}{\Omega_{ij}^2 + \Delta^2}\,\sin^2\!\left(\frac{\sqrt{\Omega_{ij}^2 + \Delta^2}\;t}{2}\right),
\end{equation}
and its average over the evolution time $T$ is
\begin{equation}
\bar p_j(\Delta) = \frac{1}{2}\,\frac{\Omega_{ij}^2}{\Omega_{ij}^2 + \Delta^2}\left[1 - \frac{\sin\!\big(\sqrt{\Omega_{ij}^2 + \Delta^2}\,T\big)}{\sqrt{\Omega_{ij}^2 + \Delta^2}\,T}\right].
\label{eq:s_lorentzian}
\end{equation}
For $\Omega_{ij} T \gg 1$ the bracket tends to one and the line is a Lorentzian of height $1/2$ and full width at half maximum
\begin{equation}
\Gamma = 2\Omega_{ij} \;\propto\; B_x .
\label{eq:s_broadening}
\end{equation}
The second term in the bracket decays as $1/(\Omega_{ij}T)$; for weak lines, $\Omega_{ij}T \lesssim 1$, it reduces the height and makes the width of order $1/T$, which for $T = 5~\mu$s corresponds to about $0.2$~MHz. This is the regime of the weakest features of our maps.

Two remarks are needed for the interpretation of our maps. First, there is no $T_2$ in the model, so the absolute linewidths are not predictions of experimental linewidths. The \emph{relative} broadening between the $0.2$~G and the $4$~G maps, and the positions of all resonances, are. Second, because $\Omega_{ij}$ depends on the matrix element and not only on $B_x$, different transitions broaden by different amounts at the same amplitude. The $\Delta m_\mathrm{S} = \pm 2$ lines $\delta$ and $\varepsilon$ are about four times narrower than $\beta$ and $\gamma$ at the same $B_x$, which is visible in Fig.~1e. The observable of the maps is the population of the $m_\mathrm{S} = \pm 3/2$ subspace averaged over the initial mixture $\rho_{\pm 1/2}$, so the height of a single line in the maps is $1/4$ rather than $1/2$ when only one of the two initial states is driven.

The same argument also sets the visibility threshold of the multiphoton replicas. An $n$-photon process has an effective Rabi frequency scaling as $\Omega^{(n)} \sim \Omega (\Omega/\omega)^{\,n-1}$, so the $n$-photon line only becomes visible when $\Omega$ is an appreciable fraction of the drive frequency, and when $\Omega^{(n)}T$ is not small. At $B_x = 0.2$~G this ratio is of order $10^{-2}$ and no replica is seen. At $4$~G it is of order $0.1$ and the two-photon lines are strong while the three-photon lines are weak but resolvable, which is exactly the hierarchy observed in Figs.~1e and 2b.

\section{Floquet analysis of the frequency-independent $M_1$ and $M_2$ features}
\label{sn:floquet}

This note derives the assignment of the two nearly frequency-independent features of Fig.~2a and b as zero-photon Floquet resonances, and works out the selection rules, the amplitude scaling and the frequency dependence that are quoted in the main text.

The full Hamiltonian is time periodic with period $T = 2\pi/\omega$,
\begin{gather}
\hat H(t) = \hat H_0 + \hat V \cos(\omega t),
\qquad
\hat V = g_\perp \mu_B B_x\, S_x + g_{3\perp}\mu_B B_x\, \hat T ,
\label{eq:s_Ht}\\
\hat T = \frac{\{S_+^2, S_z\} - \{S_-^2, S_z\}}{2i}, \qquad \{\hat X, \hat Y\} = \tfrac{1}{2}(\hat X\hat Y + \hat Y\hat X),
\nonumber
\end{gather}
where $\hat H_0$ is the static Hamiltonian of Eq.~\ref{eq:s_static}, $B_x$ is the drive amplitude, and $\hat T$ is the Hermitian cubic transverse operator, written with the symmetrised product of Simin \textit{et al.}~\cite{simin_all-optical_2016} (not the usual anticommutator, see Supplementary Note~\ref{sn:geff}). By the Floquet theorem the solutions of the Schrödinger equation are $\lvert\psi_a(t)\rangle = e^{-\mathrm{i}\epsilon_a t/\hbar}\lvert u_a(t)\rangle$ with $\lvert u_a(t+T)\rangle = \lvert u_a(t)\rangle$, and the quasi-energies $\epsilon_a$ are the eigenvalues of the Floquet Hamiltonian
\begin{equation}
\hat H_\mathrm{F} = \hat H(t) - \mathrm{i}\hbar \partial_t
\label{eq:s_HF}
\end{equation}
acting on the extended Hilbert space $\mathcal{H}\otimes\mathcal{L}_T$. In the product basis $\lvert a, n\rangle = \lvert a\rangle \, e^{\mathrm{i}n\omega t}$, where $\lvert a\rangle$ are eigenstates of $\hat H_0$ with energies $E_a$ and $n \in \mathbb{Z}$ counts photons, the matrix elements of $\hat H_\mathrm{F}$ are
\begin{equation}
\langle a, n \rvert \hat H_\mathrm{F} \lvert b, n\rangle = E_a\delta_{ab} + n\hbar\omega\,\delta_{ab},
\qquad
\langle a, n\pm 1 \rvert \hat H_\mathrm{F} \lvert b, n\rangle = \frac{V_{ab}}{2} .
\label{eq:s_HFelements}
\end{equation}
The drive therefore couples only neighbouring photon sectors, which is the structural fact that the whole argument rests on.

\subsection*{Resonance condition and the $n = 0$ branch}

Two extended states $\lvert a, 0\rangle$ and $\lvert b, n\rangle$ are degenerate when
\begin{equation}
E_a - E_b = n\hbar\omega .
\label{eq:s_resonance}
\end{equation}
For $n \geq 1$ this is the $n$-photon resonance, which defines a line $\nu_n(B) = \nu_1(B)/n$ in the $(B,\nu)$ plane, with the slope reduced by the factor $n$. This reproduces the entire multiphoton ladder of Fig.~2a, including the correct slopes of $\beta/2$, $\gamma/2$, $\delta/2$, $\varepsilon/2$, $\gamma/3$ and $\delta/3$.

The branch $n = 0$ is structurally different. Equation~\ref{eq:s_resonance} then reduces to $E_a = E_b$, a condition on the static spectrum alone, which is satisfied at a fixed magnetic field \emph{for every drive frequency}. In the $(B,\nu)$ plane it is a vertical line. The V2 center has exactly two such degeneracies below $100$~G, namely GSLAC-1 and GSLAC-2 of Eq.~\ref{eq:s_gslac}, and these are precisely the fields at which $M_1$ and $M_2$ are observed.

States in the same photon sector are not coupled directly, since $\hat V$ changes $n$ by one. The leading coupling of a degenerate pair $\lvert a, 0\rangle$, $\lvert b, 0\rangle$ is therefore of second order in $\hat V$ and proceeds through the virtual intermediate states $\lvert c, \pm 1\rangle$, in which one photon is absorbed and one re-emitted, so the net photon number is unchanged. Degenerate second-order perturbation theory in the extended space gives the effective $2\times 2$ block
\begin{equation}
\hat H_\mathrm{eff} =
\begin{pmatrix}
E_a + \delta E_a & W_{ab} \\
W_{ab}^* & E_b + \delta E_b
\end{pmatrix},
\label{eq:s_Heff}
\end{equation}
with the off-diagonal element
\begin{equation}
W_{ab} = \frac{1}{2}\sum_{c \neq a,b} V_{ac}V_{cb}\,
\frac{\bar E - E_c}{(\bar E - E_c)^2 - (\hbar\omega)^2},
\qquad \bar E = \frac{E_a + E_b}{2},
\label{eq:s_W}
\end{equation}
and the diagonal Bloch-Siegert shifts
\begin{equation}
\delta E_a = \frac{1}{2}\sum_{c\neq a} \lvert V_{ac}\rvert^2\,
\frac{E_a - E_c}{(E_a - E_c)^2 - (\hbar\omega)^2} .
\label{eq:s_BS}
\end{equation}
Equations~\ref{eq:s_W} and~\ref{eq:s_BS} follow from combining the two contributions $c$ with $n = +1$ and $n = -1$ and symmetrising over the two nearly degenerate states; they reduce to the familiar Bloch-Siegert result for a two-level system.

The quasi-energies of the block are $\bar E + \tfrac{1}{2}(\delta E_a + \delta E_b) \pm \tfrac{1}{2}\sqrt{(\Delta_{ab})^2 + 4\lvert W_{ab}\rvert^2}$ with $\Delta_{ab} = (E_a + \delta E_a) - (E_b + \delta E_b)$, so the drive opens an avoided crossing of gap $2\lvert W_{ab}\rvert$ at the field where $\Delta_{ab} = 0$. The two eigenstates there are the equal superpositions $(\lvert a\rangle \pm \lvert b\rangle)/\sqrt{2}$, which makes the feature visible, because the observable of the maps is the projection onto $m_\mathrm{S} = \pm 3/2$, and at both crossings one of the two hybridised states belongs to the $\pm 3/2$ manifold.

The drive operator of Eq.~\ref{eq:s_Ht} has two parts that change $m_\mathrm{S}$ by different amounts. The term proportional to $g_\perp$ changes $m_\mathrm{S}$ by $\pm 1$, and the term proportional to $g_{3\perp}$ changes it by $\pm 2$. The product $V_{ac}V_{cb}$ in Eq.~\ref{eq:s_W} therefore admits only the combinations listed in Supplementary Table~\ref{tab:vertices}. 

\begin{table}[h]
\centering
\caption{Second-order pathways contributing to $W_{ab}$ at the two crossings. $v_1 = g_\perp \mu_B B_x$, $v_3 = g_{3\perp}\mu_B B_x$, and $\eta = \sin\theta$ is the admixture of Eq.~\ref{eq:s_mixed_states}.}
\label{tab:vertices}
\begin{tabular}{lllll}
\toprule
Feature & Crossing pair & $\Delta m_\mathrm{S}$ & Intermediate & Leading $W_{ab}$ \\
\midrule
$M_1$ & $\lvert +1/2\rangle$, $\lvert -3/2\rangle$ & $2$ & $\lvert -1/2\rangle$ & $\propto v_1^2 \,\sqrt{3}/2$ \\
$M_2$ (via $g_{3\perp}$) & $\lvert -1/2\rangle$, $\lvert -3/2\rangle$ & $1$ & $\lvert +1/2\rangle$ & $\propto v_1 v_3 \,\sqrt{3}/2$ \\
$M_2$ (via $g_{3\parallel}$) & $\lvert -1/2\rangle$, $\eta\lvert +3/2\rangle$ & $2$ & $\lvert +1/2\rangle$ & $\propto \eta\, v_1^2 \,\sqrt{3}/2$ \\
\bottomrule
\end{tabular}
\end{table}

The consequence is a clean qualitative difference. Since $M_1$ and $M_2$ are zero-photon processes, the leading coupling contains an even number of drive vertices, and with the linear drive alone two vertices give only $\Delta m_\mathrm{S} = 0$ or $\pm 2$, since $S_x^2$ contains only these components. At GSLAC-1 the two crossing states differ by $\Delta m_\mathrm{S} = 2$, which is assembled from two successive linear vertices through $\lvert -1/2\rangle$, hence $W \propto g_\perp^2$ and $M_1$ is present even without any cubic term. At GSLAC-2 the pair differs by $\Delta m_\mathrm{S} = 1$, which an even number of linear vertices can never provide, so the linear Zeeman interaction alone cannot produce $M_2$. Each cubic term opens it. The drive term $g_{3\perp}$ supplies a $\Delta m_\mathrm{S} = \pm 2$ vertex, giving $W \propto g_\perp g_{3\perp}$. The static term $g_{3\parallel}$ mixes $\lvert +3/2\rangle$ into the state labelled $\lvert -3/2\rangle$ with amplitude $\eta$, from $\lvert -1/2\rangle$ to that component $\Delta m_\mathrm{S} = 2$, which two linear vertices can provide, giving $W \propto \eta\, g_\perp^2$. $M_2$ therefore requires at least one of the cubic terms, and it does not vanish when only $g_{3\perp}$ is set to zero.



Two predictions follow from Eq.~\ref{eq:s_W} and can be read off the maps directly.$W_{ab}$ is quadratic in $\hat V$, so $W_{ab}\propto B_x^2$. The feature is visible once $2\lvert W_{ab}\rvert$ exceeds the residual splitting and the linewidth. This is why $M_1$ and $M_2$ are absent in the $0.2$~G maps of Fig.~1c and d and prominent in the $4$~G map of Fig.~1e, since the coupling grows by a factor of $400$ between the two amplitudes.


The denominator of Eq.~\ref{eq:s_W} makes $W_{ab}$ frequency dependent in a specific way. For $\hbar\omega \ll \lvert\bar E - E_c\rvert$ the coupling is essentially the static one, $W \to \tfrac{1}{2}\sum_c V_{ac}V_{cb}/(\bar E - E_c)$. For $\hbar\omega \gg \lvert\bar E - E_c\rvert$ it falls off as
\begin{equation}
W_{ab} \simeq -\frac{1}{2(\hbar\omega)^2}\sum_c V_{ac}V_{cb}\,(\bar E - E_c) \;\propto\; \frac{1}{\omega^2},
\end{equation}
which is the gradual fading of the $M$ stripes towards the top of the maps. The same denominators enter the Bloch-Siegert shifts of Eq.~\ref{eq:s_BS} with different weights for $E_a$ and $E_b$, so the field at which $\Delta_{ab} = 0$ drifts slightly with $\omega$; this is the small tilt of the $M$ lines, which is largest at low frequency and disappears asymptotically at high frequency.


For $M_1$, the relevant intermediate state is $\lvert -1/2\rangle$ and the energy denominator is
\begin{equation}
\bar E - E_c = E(+\tfrac{1}{2}) - E(-\tfrac{1}{2}) = h\nu_\gamma(B_{\mathrm{GSLAC}\text{-}1}) = 33.9~\mathrm{MHz},
\end{equation}
that is, exactly the $\gamma$ frequency at the GSLAC-1 field. For $M_2$ the intermediate state is $\lvert +1/2\rangle$ and
\begin{equation}
\bar E - E_c = -h\nu_\varepsilon(B_{\mathrm{GSLAC}\text{-}2}) = -65.7~\mathrm{MHz},
\end{equation}
the $\varepsilon$ frequency at the GSLAC-2 field. 


The denominators of Eq.~\ref{eq:s_W} vanish when $\hbar\omega$ approaches $\lvert\bar E - E_c\rvert$. The second-order expansion then breaks down, because the intermediate state is no longer virtual but resonantly populated, and the problem must be treated as a degenerate three-level system. These two points are exactly the $P_\gamma$ and $Q_\varepsilon$ crossings of Fig.~2g and h. The Floquet description of the $M$ features and the $\Lambda$-scheme description of $P_\gamma$ and $Q_\varepsilon$ are therefore the same physics in two different regimes, separated by the resonance condition $\hbar\omega = \lvert\bar E - E_c\rvert$.


\section{Dark states and Autler-Townes splitting at the transition crossings in ladder, $\Lambda$ and V schemes}
\label{sn:cpt}

This note develops the three-level analysis of the five crossings $X$, $Y$, $Z$, $P_\gamma$ and $Q_\varepsilon$ that appear in Fig.~2 of the main text. The essential point is that a crossing of two \emph{transition lines} is not a crossing of two energy levels. It is the condition under which two driven transitions that share one level become simultaneously resonant with the same drive, so that the physics is that of a three-level system rather than of two independent two-level systems. We classify the crossings by the energy order of the three levels, as in Supplementary Table~\ref{tab:crossings}, calling a configuration a ladder ($\Xi$) when the shared level lies between the two others, a $\Lambda$ when it lies above both, and a V when it lies below both. In each case the transition between the two outer states, the third side of the triangle, becomes resonant at the same point through one of its replicas.

Let $\lvert s\rangle$ be the shared level and $\lvert 1\rangle$, $\lvert 2\rangle$ the two outer levels, driven with Rabi frequencies $\Omega_1$ and $\Omega_2$ and detunings $\Delta_1$, $\Delta_2$. In the frame rotating at the drive frequency the Hamiltonian of the triplet is
\begin{equation}
\hat H_3 = \frac{\hbar}{2}
\begin{pmatrix}
2\Delta_1 & 0 & \Omega_1 \\
0 & 2\Delta_2 & \Omega_2 \\
\Omega_1 & \Omega_2 & 0
\end{pmatrix}
\quad \text{in the basis } \{\lvert 1\rangle, \lvert 2\rangle, \lvert s\rangle\}.
\label{eq:s_H3}
\end{equation}
For a $\Lambda$ or a V $\Delta_{1,2}$  are the single-photon detunings of the two legs, while for a ladder the upper level is shifted by two photon energies, so that its rotating-frame detuning is the sum of the two single-photon detunings. Equation~\ref{eq:s_H3} therefore applies to all three configurations. It is convenient to rotate the outer pair into the bright and dark combinations
\begin{equation}
\lvert B\rangle = \frac{\Omega_1\lvert 1\rangle + \Omega_2 \lvert 2\rangle}{\Omega},
\qquad
\lvert D\rangle = \frac{\Omega_2\lvert 1\rangle - \Omega_1\lvert 2\rangle}{\Omega},
\qquad
\Omega = \sqrt{\Omega_1^2 + \Omega_2^2}.
\label{eq:s_darkstate}
\end{equation}
In this basis the coupling to $\lvert s\rangle$ becomes
\begin{equation}
\langle B \rvert \hat H_3 \lvert s\rangle = \frac{\hbar\Omega}{2},
\qquad
\langle D \rvert \hat H_3 \lvert s\rangle = 0 .
\label{eq:s_bright_dark}
\end{equation}
The dark combination is exactly decoupled from the shared level. This decoupling is exact only at \emph{two-photon resonance}, $\Delta_1 = \Delta_2$ in the notation of Eq.~\ref{eq:s_H3}. For a $\Lambda$ and a V this means that the two single-photon detunings are equal, for a ladder that their sum vanishes; in both cases the condition is
\begin{equation}
h\nu \cdot (n_1 \pm n_2) = \lvert E_1 - E_2\rvert ,
\label{eq:s_twophoton}
\end{equation}
that is, the replica of the third side of the triangle is resonant. This is precisely the condition that defines the crossing of the two transition lines in the $(B,\nu)$ plane. Away from two-photon resonance the residual detuning couples $\lvert D\rangle$ back to $\lvert B\rangle$ and the trapping is lost. This is why the effect is localised at the crossing and why its extent in magnetic field is set by the ratio of $\Omega$ to the difference of the two line slopes,
\begin{equation}
\Delta B_\mathrm{CPT} \simeq \frac{\hbar\Omega}{\lvert \partial_B(h\nu_{1}) - \partial_B(h\nu_{2})\rvert}.
\label{eq:s_cpt_width}
\end{equation}

At $Y$ and $Z$ the two outer states are $\lvert -1/2\rangle$ and $\lvert +1/2\rangle$, so the dark state lies in the $m_\mathrm{S} = \pm 1/2$ subspace. $Y$ is a ladder, $\lvert -1/2\rangle < \lvert -3/2\rangle < \lvert +1/2\rangle$, with legs $\gamma$ and $\varepsilon$ and third side $\alpha/2$; $Z$ is a multiphoton $\Lambda$ with the shared upper level $\lvert +3/2\rangle$, legs $\delta/3$ and $\beta/2$ and third side $\alpha$.

The initial state of the simulations is the fully mixed state of the $m_\mathrm{S} = \pm 1/2$ subspace, $\rho_0 = \rho_{\pm 1/2} = \tfrac{1}{2}(\lvert +1/2\rangle\langle +1/2\rvert + \lvert -1/2\rangle\langle -1/2\rvert)$, which has the same weight on $\lvert B\rangle$ and $\lvert D\rangle$ for any $\Omega_1$ and $\Omega_2$,
\begin{equation}
\langle B \rvert \rho_0 \lvert B \rangle = \langle D \rvert \rho_0 \lvert D \rangle = \tfrac{1}{2}.
\end{equation}
Exactly one half of the population is therefore trapped in $\lvert D\rangle$ and can never reach the shared $m_\mathrm{S} = \pm 3/2$ level, while off the crossing both transitions are driven independently and the whole population participates. The projection onto $m_\mathrm{S} = \pm 3/2$ is consequently reduced by a factor of about two at the crossing, which is the dark spot seen in the maps. The suppression is not complete because the trapping is only exact at the crossing point and because the drive also couples the triplet to the fourth level of the quartet.

At $P_\gamma$ and $Q_\varepsilon$ the outer states are a degenerate pair of a GSLAC. $P_\gamma$ ($12.09$~G, $33.9$~MHz) is a true V, in which the shared lower level $\lvert -1/2\rangle$ is connected by $\gamma$ to $\lvert -3/2\rangle$ and by $\alpha$ to $\lvert +1/2\rangle$, which are degenerate. $Q_\varepsilon$ ($23.43$~G, $65.7$~MHz) is a true $\Lambda$, in which the shared upper level $\lvert +1/2\rangle$ is connected by $\varepsilon$ to $\lvert -3/2\rangle$ and by $\alpha$ to $\lvert -1/2\rangle$, which are degenerate. The third side of the triangle connects the degenerate pair at zero frequency, and its Floquet resonance is $M_1$ or $M_2$. One of the outer states belongs to the initially populated subspace and the other does not, so the dark state overlaps with the initial state only partly, by $\Omega_2^2/\Omega^2$ or $\Omega_1^2/\Omega^2$ for the populated member; with the Rabi frequencies of \ref{sn:power} ($\Omega_\alpha \approx 11.2$~MHz, $\Omega_\gamma \approx 9.5$~MHz, $\Omega_\varepsilon \approx 2.4$~MHz at $B_x = 4$~G) this is about $40\%$ at $P_\gamma$ and about $5\%$ at $Q_\varepsilon$. The degenerate pair is in addition hybridised by the drive itself ($M_1$, $M_2$), which is not included in Eq.~\ref{eq:s_H3}.

At $X$ the three levels form a ladder, $\lvert -3/2\rangle < \lvert +1/2\rangle < \lvert +3/2\rangle$, with the shared level $\lvert +1/2\rangle$ in the middle, legs $\varepsilon$ and $\beta$ and third side $\zeta/2$. The dark combination of Eq.~\ref{eq:s_darkstate} lies inside the $m_\mathrm{S} = \pm 3/2$ manifold, which carries no initial population, so the initial state is not trapped; what remains is the dressing of the levels.

Diagonalising Eq.~\ref{eq:s_H3} at two-photon resonance gives the triplet of dressed states $\lvert D\rangle$ at zero shift and $(\lvert B\rangle \pm \lvert s\rangle)/\sqrt{2}$ at $\pm\hbar\Omega/2$. A frequency or field scan through the crossing therefore resolves two components separated by $\hbar\Omega$ instead of one, with a minimum in between. This is the Autler-Townes splitting, the strong-field counterpart of electromagnetically induced transparency. With $\Omega_\beta \approx 9.5$~MHz and $\Omega_\varepsilon \approx 2.4$~MHz at $B_x = 4$~G, $\Omega \approx 9.8$~MHz, and with the slope difference $\lvert 5.790 - 2.987\rvert = 2.803$~MHz/G Eq.~\ref{eq:s_cpt_width} gives a splitting of about $3.5$~G in field. The fine grid simulation of Fig.~2i shows the corresponding repulsion of the two bands. 

The distinction matters for interpretation. Where half of the initial population is genuinely trapped ($Y$, and with lower contrast $Z$), the signal is suppressed. The crossing $X$ produces a different feature, two displaced maxima with a minimum in between, because the mechanism is level dressing rather than trapping. Both are visible in Fig.~2, and their different appearance is a prediction rather than a numerical artefact.

At $Z$ the two legs are an $n_1$-photon and an $n_2$-photon process with $n_1 = 3$ ($\delta/3$) and $n_2 = 2$ ($\beta/2$). Nothing in the derivation above requires $n_1 = n_2 = 1$. The only inputs are that the two processes share one level and are simultaneously resonant, and that each can be assigned an effective Rabi frequency $\Omega^{(n)} \sim \Omega (\Omega/\omega)^{n-1}$. The two-photon resonance condition becomes
\begin{equation}
\frac{\nu_{1}(B)}{n_1} = \frac{\nu_{2}(B)}{n_2},
\end{equation}
which for $\delta/3 = \beta/2$ gives $B = 26.74$~G and $\nu = 74.9$~MHz, in agreement with Fig.~2k. At this point $3\nu = \nu_\delta$ and $2\nu = \nu_\beta$, so $\nu = \nu_\delta - \nu_\beta = \nu_\alpha$, and the third side of the triangle is the single-photon $\alpha$ transition. Because $\Omega^{(3)} \ll \Omega^{(2)} \ll \Omega$, the dark state of Eq.~\ref{eq:s_darkstate} is strongly asymmetric at $Z$, $\lvert D\rangle \simeq \lvert 1\rangle - (\Omega^{(3)}/\Omega^{(2)})\lvert 2\rangle$, and the contrast of the feature is correspondingly lower than at $Y$. The relevant observation is not the depth but the existence of the feature, which shows that coherent population trapping survives the step from single-photon to multiphoton driving, which multiplies the number of $(B,\nu)$ points at which a dark state can be engineered.

\begin{table}[h]
\centering
\caption{The five resolved crossings of driven transition lines. Positions are calculated from Supplementary Table~\ref{tab:slopes}. The type follows from the energy order of the three levels; the third side is the transition between the two outer states, whose replica is resonant at the same point.}
\label{tab:crossings}
\small
\begin{tabular}{lllllll}
\toprule
Label & Legs & Shared level & Type (energy order) & Third side & $B$ (G) & $\nu$ (MHz) \\
\midrule
$X$          & $\varepsilon$, $\beta$      & $\lvert +1/2\rangle$ & ladder, $-3/2 < +1/2 < +3/2$ & $\zeta/2$ & $49.96$ & $219.2$ \\
$Y$          & $\gamma$, $\varepsilon$     & $\lvert -3/2\rangle$ & ladder, $-1/2 < -3/2 < +1/2$ & $\alpha/2$ & $15.95$ & $22.4$  \\
$Z$          & $\delta/3$, $\beta/2$       & $\lvert +3/2\rangle$ & multiphoton $\Lambda$ & $\alpha$ & $26.74$ & $74.9$ \\
$P_\gamma$   & $\gamma$, $\alpha$    & $\lvert -1/2\rangle$ & V, upper pair degenerate & $M_1$ & $12.09$ & $33.9$ \\
$Q_\varepsilon$ & $\varepsilon$, $\alpha$ & $\lvert +1/2\rangle$ & $\Lambda$, lower pair degenerate & $M_2$ & $23.43$ & $65.7$ \\
\bottomrule
\end{tabular}
\end{table}


\section{Occupation statistics and truncation of the nuclear-spin bath}
\label{sn:hypstrength}

The V2 center is tetrahedrally coordinated, with four nearest-neighbour carbon sites and twelve second-neighbour silicon sites. The probability that at least one site of a given shell carries a magnetic isotope is $1 - (1-p)^{n}$ with $p$ the natural abundance and $n$ the number of sites, so
\begin{equation}
P(\geq 1\ {}^{29}\mathrm{Si\ in\ the\ 12\ second\ neighbours}) = 1 - (1 - 0.047)^{12} = 43.8\%,
\end{equation}
\begin{equation}
P(\geq 1\ {}^{13}\mathrm{C\ in\ the\ 4\ first\ neighbours}) = 1 - (1 - 0.011)^{4} = 4.3\%.
\end{equation}
A randomly chosen V2 center in natural-abundance material is therefore about ten times more likely to have a strongly coupled $^{29}$Si neighbour than a strongly coupled $^{13}$C neighbour. This is why the $^{29}$Si case is treated in the main text and the $^{13}$C case only briefly in Supplementary Note~\ref{sn:carbon}. The binomial distribution over the twelve second-neighbour sites gives the probabilities of the configurations that are relevant for the model,
\begin{gather}
P(N = 0) = 56.2\%, \quad P(N = 1) = 33.2\%, \quad P(N = 2) = 9.0\%, \quad P(N = 3) = 1.5\%, \nonumber\\
P(N \geq 2) = 10.6\%, \quad P(N \geq 3) = 1.6\%.
\end{gather}

Nuclei beyond the second-neighbour shell couple more weakly and contribute an unresolved broadening that is not included in the model.

The tensor of the second-neighbour site used for the single nucleus calculations (site 26 of the database~\cite{hesselmeier_measuring_2024, ivady_hyperfine_database}) is, in MHz,
\begin{equation}
A_{xx} = 8.455,\quad A_{yy} = 8.144,\quad A_{zz} = 8.297,\quad A_{xy} = 0.278,\quad A_{xz} = 0.045,\quad A_{yz} = -0.160 .
\end{equation}
The flip-flop coefficient that controls the strongest gaps is $(A_{xx}+A_{yy})/4 = 4.15$~MHz, the flip-flip coefficient $\lvert A_{xx} - A_{yy} - 2iA_{xy}\rvert/4 = 0.16$~MHz and the coefficient of $S_\pm I_z$, $\lvert A_{xz} - iA_{yz}\rvert/2 = 0.08$~MHz.

\begin{table}[h]
\centering
\caption{Hyperfine tensors (MHz) of the three $^{29}$Si sites used in the simulations, the three most strongly coupled silicon sites of the \textit{ab initio} database~\cite{hesselmeier_measuring_2024, ivady_hyperfine_database}, all on the second-neighbour shell. Distances are measured from the vacancy.}
\label{tab:tensors}
\begin{tabular}{lccccccc}
\toprule
Site & distance (\AA) & $A_{xx}$ & $A_{yy}$ & $A_{zz}$ & $A_{xy}$ & $A_{xz}$ & $A_{yz}$ \\
\midrule
$^{29}$Si, site 26 ($N \geq 1$) & $2.985$ & $8.455$ & $8.144$ & $8.297$ & $0.278$ & $0.045$ & $-0.160$ \\
$^{29}$Si, site 49 ($N \geq 2$) & $2.935$ & $7.306$ & $6.754$ & $7.605$ & $0.016$ & $0.003$ & $0.143$ \\
$^{29}$Si, site 37 ($N = 3$) & $2.977$ & $7.002$ & $7.075$ & $7.605$ & $0.192$ & $0.169$ & $-0.088$ \\
\bottomrule
\end{tabular}
\end{table}

\section{Hyperfine mixing at the GSLAC sub-anticrossings}
\label{sn:hypmix}

Adding one $I = 1/2$ nucleus doubles every electron-spin level, $\lvert m_\mathrm{S}\rangle \to \lvert m_\mathrm{S};\uparrow\rangle, \lvert m_\mathrm{S};\downarrow\rangle$, with a splitting $A_{zz}m_\mathrm{S}$ to first order, so each GSLAC fragments into four sub-crossings,
\begin{align}
\text{GSLAC-1-1, 1-2} &\quad \lvert +\tfrac{1}{2};\uparrow\rangle \leftrightarrow \lvert -\tfrac{3}{2};\downarrow\rangle,\;\;
\lvert +\tfrac{1}{2};\downarrow\rangle \leftrightarrow \lvert -\tfrac{3}{2};\uparrow\rangle
& \Delta m_\mathrm{S} = \pm 2,\; \Delta m_\mathrm{I} = \pm 1, \nonumber\\
\text{GSLAC-1-3, 1-4} &\quad \lvert +\tfrac{1}{2};\uparrow\rangle \leftrightarrow \lvert -\tfrac{3}{2};\uparrow\rangle,\;\;
\lvert +\tfrac{1}{2};\downarrow\rangle \leftrightarrow \lvert -\tfrac{3}{2};\downarrow\rangle
& \Delta m_\mathrm{S} = \pm 2,\; \Delta m_\mathrm{I} = 0, \nonumber\\
\text{GSLAC-2-1, 2-2} &\quad \lvert -\tfrac{1}{2};\uparrow\rangle \leftrightarrow \lvert -\tfrac{3}{2};\downarrow\rangle,\;\;
\lvert -\tfrac{1}{2};\downarrow\rangle \leftrightarrow \lvert -\tfrac{3}{2};\uparrow\rangle
& \Delta m_\mathrm{S} = \pm 1,\; \Delta m_\mathrm{I} = \pm 1, \nonumber\\
\text{GSLAC-2-3, 2-4} &\quad \lvert -\tfrac{1}{2};\uparrow\rangle \leftrightarrow \lvert -\tfrac{3}{2};\uparrow\rangle,\;\;
\lvert -\tfrac{1}{2};\downarrow\rangle \leftrightarrow \lvert -\tfrac{3}{2};\downarrow\rangle
& \Delta m_\mathrm{S} = \pm 1,\; \Delta m_\mathrm{I} = 0 .
\label{eq:s_subcrossings}
\end{align}
Expanding $\hat H_\mathrm{hyp} = \sum_{k,l} A_{kl}\, S_k I_l$ in ladder operators gives
\begin{align}
\hat H_\mathrm{hyp} =\;& A_{zz} S_z I_z
+ \tfrac{1}{2}\left( A_{zx} - \mathrm{i}A_{zy}\right) S_z I_+
+ \tfrac{1}{2}\left( A_{zx} + \mathrm{i}A_{zy}\right) S_z I_- \nonumber\\
&+ \tfrac{1}{2}\left( A_{xz} - \mathrm{i}A_{yz}\right) S_+ I_z
+ \tfrac{1}{2}\left( A_{xz} + \mathrm{i}A_{yz}\right) S_- I_z \nonumber\\
&+ \tfrac{1}{4}\left( A_{xx} + A_{yy} + \mathrm{i}A_{xy} - \mathrm{i}A_{yx}\right) S_+ I_- \nonumber\\
&+ \tfrac{1}{4}\left( A_{xx} + A_{yy} - \mathrm{i}A_{xy} + \mathrm{i}A_{yx}\right) S_- I_+ \nonumber\\
&+ \tfrac{1}{4}\left( A_{xx} - A_{yy} - \mathrm{i}A_{xy} - \mathrm{i}A_{yx}\right) S_+ I_+ \nonumber\\
&+ \tfrac{1}{4}\left( A_{xx} - A_{yy} + \mathrm{i}A_{xy} + \mathrm{i}A_{yx}\right) S_- I_- .
\label{eq:s_hyp_ladder}
\end{align}
The secular term $A_{zz}S_zI_z$ only splits the levels. The flip-flop terms $S_\pm I_\mp$ and the flip-flip terms $S_\pm I_\pm$ change both $m_\mathrm{S}$ and $m_\mathrm{I}$ by one, and the $S_\pm I_z$ terms change only $m_\mathrm{S}$. Since the interaction is bilinear in the spin operators, no term changes $m_\mathrm{S}$ by two. The fields and gaps of the eight sub-crossings, obtained by exact diagonalisation of the $8\times 8$ Hamiltonian with the tensor of site 26, are listed in Supplementary Table~\ref{tab:gaps}.

\begin{table}[h]
\centering
\caption{Sub-crossing fields and gaps for one $^{29}$Si (site 26), from exact diagonalisation. The opening mechanism refers to Eq.~\ref{eq:s_hyp_ladder} and to the $\eta$ admixture of Eq.~\ref{eq:s_mixed_states}.}
\label{tab:gaps}
\small
\begin{tabular}{llll}
\toprule
\parbox[t]{2.4cm}{\raggedright Field (G)} & \parbox[t]{2.1cm}{\raggedright Gap} & \parbox[t]{4.0cm}{\raggedright Crossing pair} & \parbox[t]{5.2cm}{\raggedright Opening mechanism} \\
\midrule
\parbox[t]{2.4cm}{\raggedright $11.10$} & \parbox[t]{2.1cm}{\raggedright $159$~kHz} & \parbox[t]{4.0cm}{\raggedright GSLAC-1, $\Delta m_\mathrm{I} = 0$} & \parbox[t]{5.2cm}{\raggedright second order} \\
\parbox[t]{2.4cm}{\raggedright $11.36$} & \parbox[t]{2.1cm}{\raggedright $68$~kHz} & \parbox[t]{4.0cm}{\raggedright GSLAC-1, flip-flip} & \parbox[t]{5.2cm}{\raggedright $\eta$ admixture and $S_- I_-$ (weakest)} \\
\parbox[t]{2.4cm}{\raggedright $12.84$} & \parbox[t]{2.1cm}{\raggedright $\approx 2.3$~MHz} & \parbox[t]{4.0cm}{\raggedright GSLAC-1, flip-flop} & \parbox[t]{5.2cm}{\raggedright $\eta$ admixture and $S_- I_+$ (strongest), coupling $\approx 1.0$~MHz} \\
\parbox[t]{2.4cm}{\raggedright $13.04$} & \parbox[t]{2.1cm}{\raggedright $113$~kHz} & \parbox[t]{4.0cm}{\raggedright GSLAC-1, $\Delta m_\mathrm{I} = 0$} & \parbox[t]{5.2cm}{\raggedright second order} \\
\parbox[t]{2.4cm}{\raggedright $19.38$, $23.30$, $26.41$} & \parbox[t]{2.1cm}{\raggedright $128$, $247$, $543$~kHz} & \parbox[t]{4.0cm}{\raggedright GSLAC-2, flip-flip and $\Delta m_\mathrm{I} = 0$} & \parbox[t]{5.2cm}{\raggedright $S_\pm I_\pm$, $S_\pm I_z$} \\
\parbox[t]{2.4cm}{\raggedright $\approx 20.7$} & \parbox[t]{2.1cm}{\raggedright of order $14$~MHz} & \parbox[t]{4.0cm}{\raggedright GSLAC-2, flip-flop} & \parbox[t]{5.2cm}{\raggedright $S_+ I_-$ directly, coupling $\approx 7$~MHz} \\
\bottomrule
\end{tabular}
\end{table}

At GSLAC-2 the crossing pairs differ by $\Delta m_\mathrm{S} = \pm 1$, so all four sub-crossings open at first order. The flip-flop pair $\lvert -1/2;\downarrow\rangle$, $\lvert -3/2;\uparrow\rangle$ is coupled with $\sqrt{3}\,(A_{xx}+A_{yy})/4 \approx 7.2$~MHz, which opens a gap of order $14$~MHz and, with the $\gamma$ slope of $2.99$~MHz/G, a mixing range of about $9.6$~G. This is the broad band L$_{2;4}$ of Fig.~3c. The other three pairs, coupled through the small flip-flip and $S_\pm I_z$ coefficients, have gaps of $0.13$ to $0.54$~MHz and appear as the sharp lines L$_{2;1}$ to L$_{2;3}$.

At GSLAC-1 the pairs differ by $\Delta m_\mathrm{S} = \pm 2$, which no hyperfine term supplies in one step. The leading mechanism is the static cubic admixture of Supplementary Note~\ref{sn:geff}. Because $\lvert \widetilde{-3/2}\rangle$ carries an amplitude $\eta = 0.145$ of $\lvert +3/2\rangle$, the flip-flop term $S_- I_+$ couples $\lvert +1/2;\uparrow\rangle$ and $\lvert \widetilde{-3/2};\downarrow\rangle$ with
\begin{equation}
\langle +\tfrac{1}{2};\uparrow \rvert \hat H_\mathrm{hyp} \lvert \widetilde{-\tfrac{3}{2}};\downarrow \rangle
\;\simeq\; \eta \, \langle +\tfrac{1}{2};\uparrow \rvert \hat H_\mathrm{hyp} \lvert +\tfrac{3}{2};\downarrow \rangle
\;=\; \eta\,\sqrt{3}\,\frac{A_{xx}+A_{yy}}{4} \approx 1.0~\mathrm{MHz}.
\label{eq:s_gslac1_pathway}
\end{equation}
which gives the largest GSLAC-1 gap, about $2.3$~MHz at $12.84$~G. The flip-flip pair has the weakest gap, $68$~kHz at $11.36$~G. The two $\Delta m_\mathrm{I} = 0$ pairs have gaps of $159$ and $113$~kHz, much larger than the roughly $10$~kHz expected from $S_- I_z$ acting on the $\eta$ component, which shows that a second-order hyperfine pathway through $\lvert -1/2\rangle$ contributes as well. Without the static cubic term the large GSLAC-1 gap would vanish. 

The L features are static. Near a sub-crossing the initial state $\rho_{\pm 1/2}$ is not an eigenstate and oscillates into the $\pm 3/2$ manifold at the gap frequency, so the time averaged projection is non-zero at any drive frequency and amplitude. A feature is fully developed only if the gap times the averaging time exceeds about one, so the $68$~kHz gap, which needs more than about $15~\mu$s, is only partly visible in the $5~\mu$s maps. With the field step of $0.2$~G, the GSLAC-1 sub-crossings at $11.10$ and $11.36$~G and at $12.84$ and $13.04$~G merge into the two features L$_{1;1}$ and L$_{1;2}$.

The narrow peaks in the frequency cuts of Fig.~4 of the main text are $\delta$ transitions with a nuclear spin flip. For $N = 1$ at $B = 40$~G, exact diagonalisation gives the line $\lvert -1/2;\uparrow\rangle \to \lvert +3/2;\downarrow\rangle$ at $298.6$~MHz, with a drive matrix element about ten times smaller than those of the two allowed $\delta$ components at $293.0$ and $310.2$~MHz. It is enabled by the flip-flop term, which admixes about $0.5\%$ of $\lvert +1/2;\downarrow\rangle$ into $\lvert -1/2;\uparrow\rangle$, so that the strong linear drive element between $\lvert +1/2\rangle$ and $\lvert +3/2\rangle$ connects the initial state to $\lvert +3/2;\downarrow\rangle$. The second flip line, at $304.6$~MHz, has a matrix element smaller by another factor of $25$ and is not visible. Because the time averaged projection saturates for any resonant transition whose Rabi period is shorter than the averaging time, the weak line is as high as the allowed ones but much narrower, about $0.5$~MHz instead of $4.5$~MHz at $B_x = 4$~G. Keeping only the secular term $A_{zz}S_zI_z$ in the simulation removes these peaks and leaves the allowed doublet unchanged.

\section{Substituting a $^{13}$C nuclear spin}
\label{sn:carbon}

A nearest-neighbour $^{13}$C nucleus also has $I = 1/2$, so the Hilbert space is the same as for one $^{29}$Si and only the nuclear $g$ factor and the hyperfine tensor change. The size of the coupling, however, changes the character of the problem rather than only its scale. The couplings of the two inequivalent first-neighbour carbon sites, about $80.4$~MHz (C$_\mathrm{Ia}$) and $37.0$~MHz (C$_\mathrm{Ib}$), are of the same order as the zero-field splitting $2D = 70$~MHz, while the second-neighbour $^{29}$Si couplings are about $8$~MHz. The hyperfine interaction is then not a small perturbation of the electron spin quartet.

\begin{figure}[h!]
\centering
\includegraphics[width=0.7\linewidth]{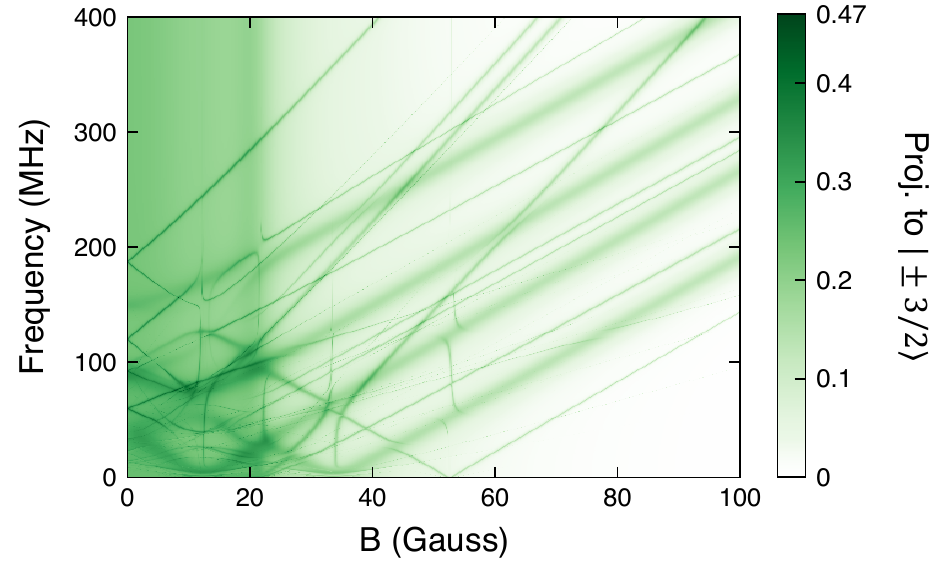}
\caption{\textbf{Driven response with a single $^{13}$C nuclear spin.} Time averaged projection onto the $m_\mathrm{S} = \pm 3/2$ subspace as a function of magnetic field and drive frequency, with one $^{13}$C nuclear spin in place of the $^{29}$Si nuclear spin of the main text. The hyperfine interaction splits every transition into two components with a gap much larger than for $^{29}$Si, and the mixing of the $m_\mathrm{S} = \pm 1/2$ and $\pm 3/2$ states at low field is strongly enhanced.}
\label{fig:s8}
\end{figure}

Supplementary Fig.~\ref{fig:s8} shows the map obtained when the nuclear spin of the single-nucleus calculation of the main text is a $^{13}$C instead of a $^{29}$Si. The structure of the spectrum is preserved, since every transition of the electron spin quartet is still split into two components that keep a common slope, but the splitting is much larger than for $^{29}$Si because the $A_{zz}$ component is about one order of magnitude larger. The state mixing is also much stronger. The frequency independent background, which for $^{29}$Si is confined to narrow lines at the sub-crossing fields, now covers the whole frequency range at low field and ends sharply at about $22$~G, close to the GSLAC-2 field, and the number of resolved lines at low field is considerably larger.

Because the hyperfine splitting of the levels is as large as the splitting that defines the GSLACs, the sub-crossings move far away from the bare GSLAC fields, and the perturbative classification of Supplementary Note~\ref{sn:hypmix} (first and second order gaps, weak flip-flip and $S_\pm I_z$ channels) can no longer be taken over. A complete analysis would require the full tensors of the carbon sites and dedicated simulations, and we therefore limit the discussion of $^{13}$C to the qualitative features of Supplementary Fig.~\ref{fig:s8}.

The trade-off is the one quantified in Supplementary Note~\ref{sn:hypstrength}. A strongly coupled $^{13}$C neighbour occurs in only about $4\%$ of the defects, against $44\%$ for a strongly coupled $^{29}$Si, so $^{13}$C is the more capable but less available register. Where it is present, the larger splitting relaxes the frequency selectivity needed to address a single nuclear spin state by about one order of magnitude, which is an advantage for fast, broadband pulses.

\newpage

\bibliography{references}